\pdfoutput=1
\documentclass[11pt,letterpaper]{article}
\usepackage[margin=1in]{geometry}
\usepackage{amsmath,amssymb}
\usepackage[utf8]{inputenc}
\usepackage[T1]{fontenc}
\usepackage{newtxtext,newtxmath}
\usepackage{textcomp}
\usepackage{cite}

\usepackage[hidelinks]{hyperref}
\usepackage[right]{lineno}
\usepackage{microtype}
\usepackage[table]{xcolor}
\usepackage{array}
\usepackage{booktabs}
\usepackage{siunitx}
\usepackage{graphicx}
\usepackage{setspace}
\usepackage[aboveskip=4pt,labelfont=bf,labelsep=period,justification=justified,singlelinecheck=off]{caption}

\graphicspath{{figures/}}

\makeatletter
\renewcommand{\@biblabel}[1]{#1.}
\makeatother

\newif\ifsubmission
\submissiontrue

\begin{document}

\begin{flushleft}
{\LARGE\bfseries Polymerization kinetics and the shape of sickled red cells\par}
\medskip
{\large Short title: Kinetics and shape of sickled red cells\par}
\bigskip
Zhaojie Chai$^{1\dagger\ast}$, Jianlu Zheng$^{2\dagger}$, He Li$^{3}$, Ming Dao$^{2\ast}$ and George Em Karniadakis$^{1\ast}$

\medskip
{\small
$^{1}$Division of Applied Mathematics, Brown University, Providence, RI 02912, USA.

$^{2}$Department of Materials Science and Engineering, Massachusetts Institute of Technology, Cambridge, MA 02139, USA.

$^{3}$School of Chemical, Materials and Biomedical Engineering, University of Georgia, Athens, GA 30602, USA.

$^{\dagger}$These authors contributed equally to this work.

$^{\ast}$Corresponding authors.}
\end{flushleft}

\section*{Abstract}
Sickled red cells take several shapes, and experiments tie them to how hemoglobin S polymerizes. We connect them with a kinetic model and a cell simulation. The model uses published rate laws and turns the oxygen history into polymer domains, growth speed and side fibers. The simulation grows the fibers inside a
deformable red cell, and they push the membrane. With a membrane that relaxes between growth steps and a fixed ratio of side-fiber rate to speed, the growth speed
sets only the time. The number of domains, this ratio and the amount of polymer set the shape. One domain with few side fibers gives a long pointed cell, several give three to six points and forty the roundest cell. Cells of a patient's blood in a microfluidic device
change either from one place or all over at once, as one domain or many domains do in the simulation. Published
nucleation data leave the number open: one typical cell gets one, 5 or 77 domains. In repeated deoxygenation leftover
polymer would shorten the delay and change the domain number.

\paragraph*{Teaser.} Growing hemoglobin fibers inside a simulated red cell show how polymerization kinetics set the
sickled shape.

\section*{Introduction}
Sickle cell disease starts from one change in hemoglobin~\cite{pauling1949,kato2018}. Hemoglobin S (HbS) that has lost
its oxygen assembles into long stiff fibers~\cite{noguchi1985,eaton1990,vekilov2007}. The fibers fill the red cell and
push its membrane. The cell loses its biconcave shape and becomes stiff~\cite{dong1992,itoh1995}. Stiff and pointed
cells block small vessels~\cite{barabino2010,lei2013probing}. The mechanics of red cells also change in
malaria~\cite{suresh2005connections}. Particle simulations have described how healthy and altered red cells deform,
adhere and pass narrow
openings~\cite{pivkin2016biomechanics,Li2018Mechanics,chai2024silico,chai2026quantifying,chai2026stomatocyte,chai2026reticulocyte,chai2026pocked,chai2026echinocyte,chai2026adhesion,chai2026multiscale}.
In such simulations the shape of the cell is given at the start. In sickle cell disease the shape is made inside the
cell, so it has to be computed.

The sickled cell has no single shape. A fast loss of oxygen makes most cells granular within minutes. A long
deoxygenation gives elongated cells, and a slow loss over 30 min gives the typical sickle and holly-leaf
cells~\cite{kaul1991}. Corbett et al.\ counted the domains of aligned polymer in single cells. Sickle and holly-leaf
cells held one or a few domains, and the number rose with the hemoglobin concentration up to the many domains of the
compact cells~\cite{corbett1995}. A domain starts with a single homogeneous nucleation
event~\cite{ferrone1985,galkin2004}. Christoph et al.\ therefore concluded that the rate of homogeneous nucleation sets
the density of the domains and with it the shape of the cell~\cite{christoph2005}. In sickle trait cells the larger
distortions go with fewer homogeneous nuclei and so with fewer domains~\cite{li2017kinetic}.

The kinetics behind these events are known in detail. Fibers form by homogeneous nucleation in the solution and by
heterogeneous nucleation on the fibers that already exist~\cite{ferrone1980,ferrone1985,samuel1990,briehl1995}. We call
the fibers of the second kind side fibers. A delay
precedes the polymer. It depends on about the 30th power of the concentration~\cite{hofrichter1974} and lies between
1~ms and more than 100~s in single cells~\cite{coletta1982}. The delay keeps most cells from sickling in the
circulation~\cite{mozzarelli1987}. Sickling takes 2~s at zero oxygen in cells of patients and 70~s in cells with sickle
trait~\cite{zarkowsky1975}. Kinetic models give the time and the amount of
polymer~\cite{cellmer2016,li2017kinetic,lu2019sickling,henry2020}. They do not give the shape.

Simulations of the shape have so far taken the polymer as given. Lei and Karniadakis grew one polymer domain in a red
cell. They found that the angular width of the domain, an input, sets the final shape first of
all~\cite{lei2012predicting}. They grew one domain per cell and left heterogeneous nucleation out. Li et al.\
simulated chiral hemoglobin molecules that assemble into fibers, and they placed fibers inside
cells~\cite{li2012chirality}. A patient-specific simulation distorted the cell with a surface tension in place of
fibers~\cite{li2017patient}. Fibers and whole cells have been simulated at the resolution of
proteins~\cite{lu2016,lu2017,tang2017}. Lu et al.\ used simulated bundles to set the amount of polymer at which a cell
counts as sickled~\cite{lu2019sickling}.

Here we join the kinetics and the mechanics. A kinetic model with published rate laws turns the oxygen history of a
cell into four numbers: the number of polymer domains, the growth speed of a fiber end, the rate of side fibers and the
amount of polymer. A cell simulation grows the fibers by these numbers inside a deformable red cell. The fibers push the
membrane, and the cell takes the shape that results. No shape enters the simulation. Three numbers of the mechanics are set by hand: the stall force of a growing end, the tilt of a new side fiber and the number of membrane steps per growth step. We ask which of the four numbers set the shape and which values a real
cell can have. The answer to the first question holds at a fixed number of membrane steps per growth step. At a fixed ratio of the side-fiber rate to the growth speed, the speed sets the time. The number of domains, this ratio and the amount of polymer set the shape. The answer to the second is open. The published measurements of nucleation differ by
many orders of magnitude, and we show what this means for the shape. At the end we use the model for repeated
deoxygenation. There it gives a hypothesis that measurements can test. Last we set simulated cells beside cells of one blood sample in the experiment. A cell that changes late starts at
one place, as a cell with one domain does. Cells that change early change all over at once, as cells with many domains
do.

\section*{Results}

\subsection*{From oxygen to shape}
\begin{figure}[!htbp]
\centering
\includegraphics[width=0.84\textwidth]{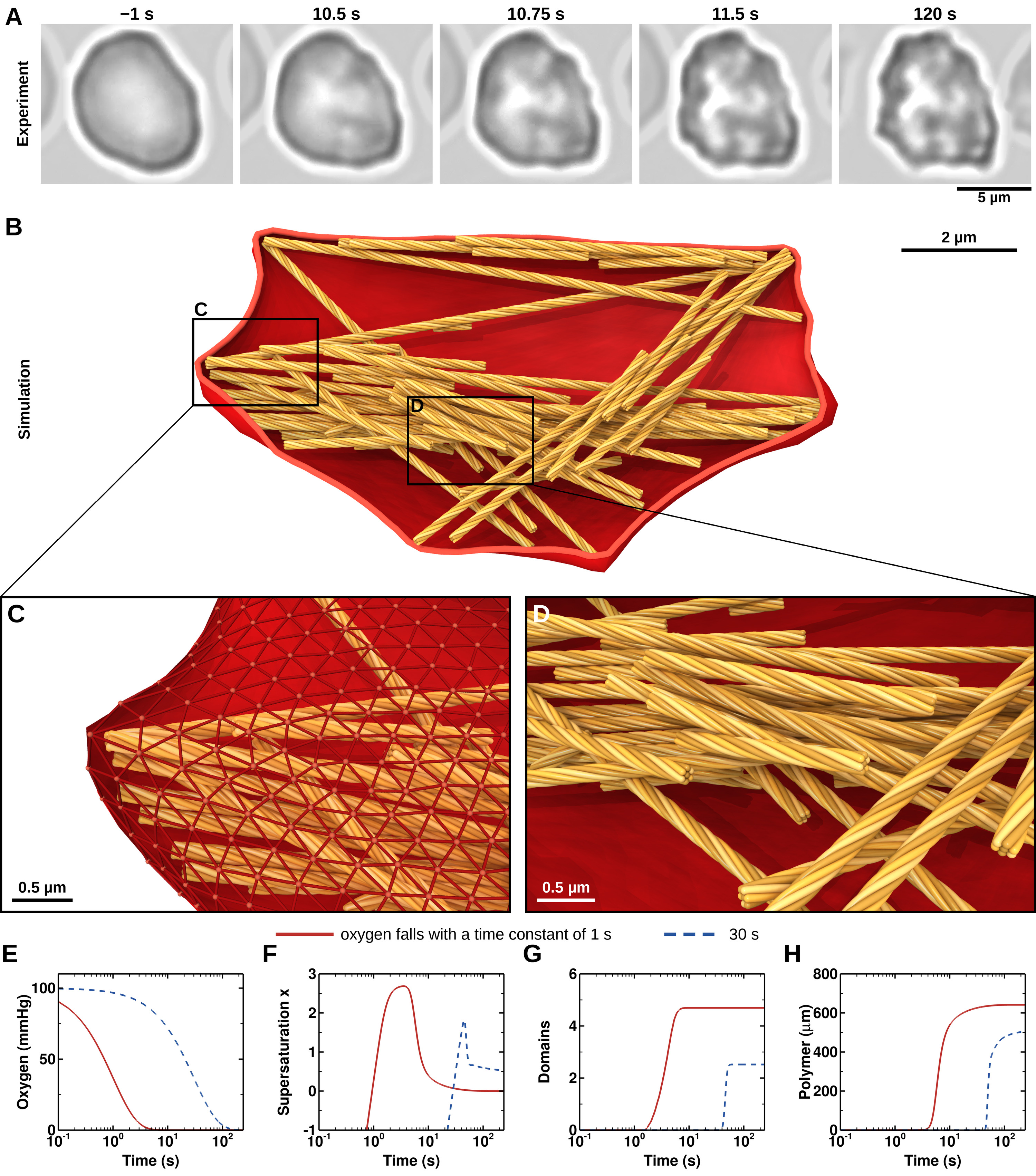}
\caption{\textbf{From oxygen to the shape of a cell.} (A) A red cell of a patient with sickle cell disease in the
experiment, 1~s before and 10.5 to 120~s after the gas above it is switched to 2\% oxygen (bright field, room
temperature). Outside the outline of the cell the contrast is reduced to 30\% (Materials and Methods). The frames
without this step are in fig.~S9. (B) Simulated cell with eight domains after growth, cut open to
show the chains (one chain stands for a bundle of 100 fibers and is drawn as a rope of seven strands; side-fiber rate 0.575 per \si{\micro\meter} and s; 237
\si{\micro\meter} of chain). The boxes mark C and D. (C) A bundle end under the membrane. The lines are the edges of
the membrane mesh. (D) Chains of several domains with their side chains. (E to H) Kinetic model of a cell with 35.4 g/dl of
hemoglobin (HbS 85.4\%, fetal hemoglobin HbF 11.3\%, 90 fl, 37\,$^\circ$C) when the oxygen pressure falls from 100 mmHg to zero with a
time constant of 1 s (red) or 30 s (blue). (E) Oxygen pressure. (F) Supersaturation $x$. (G) Domains per cell (mean of
1,000 cells). (H) Polymer as chain length (fiber length over 100). Scale bars 5 \si{\micro\meter} (A), 2 \si{\micro\meter} (B)
and 0.5 \si{\micro\meter} at the depth of the image center (C and D).}
\label{fig:overview}
\end{figure}

Figure~\ref{fig:overview}A shows the change that we want to explain. A red cell of a patient with sickle cell disease
lies in a microfluidic device, and at time zero the gas above it is switched to 2\% oxygen (Materials and Methods). At
10.5~s a texture appears in the smooth cell. One second later the cell is rough, and at 120~s its outline is uneven.
The calculation has two parts. The first part is a kinetic model of one cell without space. It follows the oxygen
pressure around the cell, the saturation of the hemoglobin and the supersaturation $x$ of the deoxygenated HbS
(Materials and Methods). After a delay homogeneous nuclei form at random, and each nucleus starts one domain. The
fibers grow at both ends and new fibers form on the fibers that exist. The polymer takes hemoglobin from the solution.
So the supersaturation falls, and nucleation and growth slow down. The rate laws are those of Lu et
al.~\cite{lu2019sickling} (table~S1). The second part is a simulation of the cell. The membrane is a closed mesh of 2,562
vertices. A domain starts as a short chain of beads at a random place and in a random direction. One chain stands for
a bundle of 100 fibers~\cite{lei2012predicting}. Chains grow at both ends. Side chains start beside older chains. The
tips push the membrane, and the push of the membrane slows the growth.

Four numbers pass from the model to the simulation: the number of domains, the growth speed $v$ of an end, the rate $k$
of side fibers per length of fiber and time, and the polymer that the cell makes. Everything else is the same in every cell of the shape map. Figure~\ref{fig:overview}B shows a result. Eight domains have made 237~\si{\micro\meter} of chain with a
side-fiber rate of 0.575 per \si{\micro\meter} and s. The cell has stretched 1.6 times and has six points. The bundles
end in the points, where the membrane covers a tip closely (Fig.~\ref{fig:overview}C). Behind the tips the side chains run beside their parents at small angles (Fig.~\ref{fig:overview}D).

The oxygen enters through the model. Figure~\ref{fig:overview}, E to H, shows a cell with 35.4~g/dl of hemoglobin when
the oxygen pressure falls from 100~mmHg to zero. With a time constant of 1~s the first nucleus forms after 2.35~s, the cell gets 4 domains (medians) and it makes
642~\si{\micro\meter} of chain in 240~s (639~\si{\micro\meter} in the first 66~s). With a time constant of 30~s the first nucleus forms after 43.8~s, the cell
gets 2 domains and it makes 506~\si{\micro\meter} of chain in 240~s. A slow loss of oxygen
therefore gives fewer domains. After the slow loss $x$ is still 0.5 at 240~s. The fibers have then reached the length at which they stop
(8~\si{\micro\meter}, an assumption), so in slow and dilute conditions the amount of polymer depends on that length.

\subsection*{Checks against published rates}
\begin{figure}[!htbp]
\centering
\includegraphics[width=\textwidth]{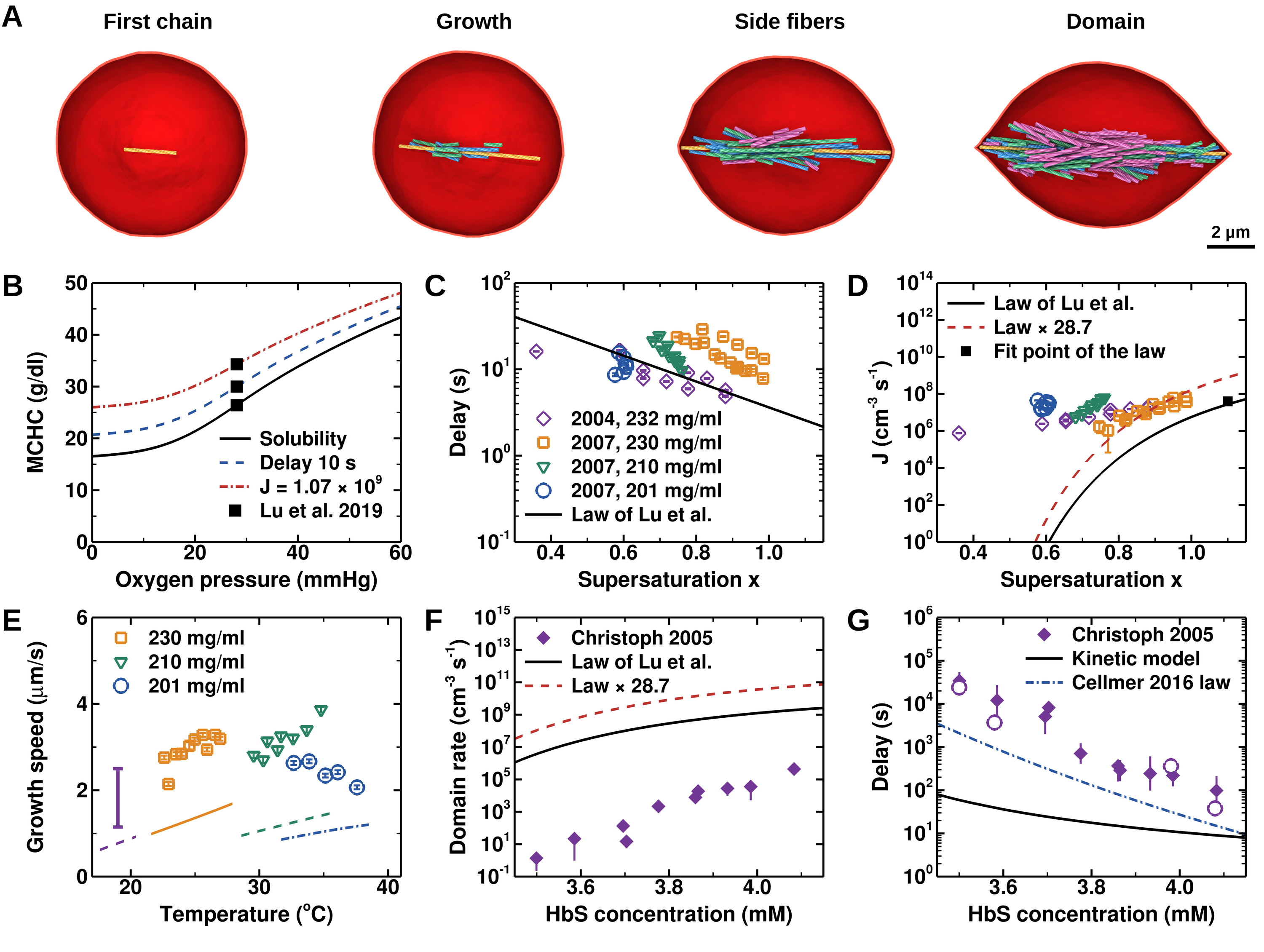}
\caption{\textbf{Growth of one domain and checks of the kinetic model.} (A) One domain of a simulated cell, cut open: the first chain
(amber), its side chains (blue), their side chains (green) and later ones (pink), with 2, 19, 81 and 239
\si{\micro\meter} of chain (side-fiber rate 2.3 per \si{\micro\meter} and s). The first chain starts in the middle of the cell (section~S8). Each cell is seen along its thin axis. Scale bar 2 \si{\micro\meter} at the depth of the image center.
(B) Thresholds of the model for pure HbS at 37\,$^\circ$C
in the plane of hemoglobin concentration and oxygen pressure. Black: solubility ($x=0$ in Eq.~2). Blue dashed: delay of 10 s. Red
dash-dotted: homogeneous nucleation rate of $1.07\times10^9$ cm$^{-3}$ s$^{-1}$ (about one nucleus per cell in 10 s) with the nucleus size rounded up.
Squares: values printed by Lu et al.~\cite{lu2019sickling} at 28.1 mmHg. (C) Delay against supersaturation $x$: Galkin
and Vekilov~\cite{galkin2004} (diamonds) and Galkin et al.~\cite{galkin2007} (230, 210 and 201 mg/ml) with the law of
Lu et al. (D) Homogeneous nucleation rate $J$ against $x$ for the same data with the published law and with its
prefactor times 28.7. Black square: the value that fixed the prefactor (the line lies 0.16 decades below it). (E) Growth speed against temperature: data of
2007 (symbols), the range given in 2004 at 19\,$^\circ$C (purple bar) and twice the end speed of the model (lines).
(F) Rate of domain formation at 30\,$^\circ$C: Christoph et al.~\cite{christoph2005} and the nucleation rate of the two
laws. (G) Delay of progress curves at 30\,$^\circ$C: Christoph et al.\ (filled diamonds: their fig.~4C; open circles: their fig.~3), the kinetic model and the
delay law of Cellmer et al.~\cite{cellmer2016}.}
\label{fig:kinetics}
\end{figure}

We first compare the model with published calculations and measurements (Fig.~\ref{fig:kinetics}). The model follows the steps
that Fig.~\ref{fig:kinetics}A shows in a simulated cell. A nucleus forms, its fiber grows at both ends, side fibers start
on it and branch again, and the chains of one nucleus make a domain. With the nucleus
size rounded up as published, its thresholds at 28.1~mmHg are 26.45, 29.99 and 34.29~g/dl. Lu et al.\ print 26.4, 30.0
and 34.3~g/dl~\cite{lu2019sickling} (Fig.~\ref{fig:kinetics}B). The cells below use a continuous nucleus size. It
moves the third threshold to 33.76~g/dl. With the settings of Lu et al.\ 8 of 11 comparisons with their calculation agree.
With mass balance and the length limit 3 of them do (section~S2).

By medians of the series the nucleation delay and the growth speed agree with measurements within a factor of three. Over the data of Galkin and
Vekilov~\cite{galkin2004} and Galkin, Nagel and Vekilov~\cite{galkin2007} the measured delay is 0.79 to 2.72 times the
law (medians of the series; single values 0.49 to 4.28, Fig.~\ref{fig:kinetics}C). The measured growth speed is 2.23 to
2.65 times that of the model (Fig.~\ref{fig:kinetics}E).

The nucleation rate does not agree (Fig.~\ref{fig:kinetics}D and table~S2). In the same data the measured rate $J$ lies 1.5 to 7.8
decades above the law, again by medians of the series. The dependence on $x$ differs too. In the three series that span
a range of $x$ the logarithm of $J$ rises by 2.8 to 13.2 per unit of $x$, and the law rises by 11 to 20. The law was
fixed with one value, $J=4\times10^7$ cm$^{-3}$ s$^{-1}$ at $x=1.1$~\cite{lu2019sickling}. A second kind of measurement
points the other way. The rate of domain formation that Christoph et al.\ counted at 30\,$^\circ$C lies 3.6 to 6.8
decades below the law for $x$ of 0.98 to 1.67 (Fig.~\ref{fig:kinetics}F), and the delays of their progress curves are 4 to 576 times longer than those of the model (Fig.~\ref{fig:kinetics}G). They report that domains form at a rate more
than ten times below the rate of nucleation~\cite{christoph2005}. So the number of domains in a cell is open on both
sides. We carry two cases through the paper. One is the published law. The other multiplies its prefactor by 28.7, the
median gap to the data at 230 mg/ml. This second value is a choice. With the median gap of the 2004 data (2,218) a cell with 35.4~g/dl would get 1,834 domains (fig.~S4). Few of these data reach the supersaturations of a cell. The measured $J$ has $x$ up to 0.99 and the counted domains up to
1.67. The first nuclei of the cells below form at $x$ of 1.1 to 4.5, and only 8 of the 36 conditions that we
use below lie at 1.67 or less. Section~S2 gives the checks (figs.~S1 to S4).

\subsection*{Polymer domains in one cell}
\begin{figure}[!htbp]
\centering
\includegraphics[width=\textwidth]{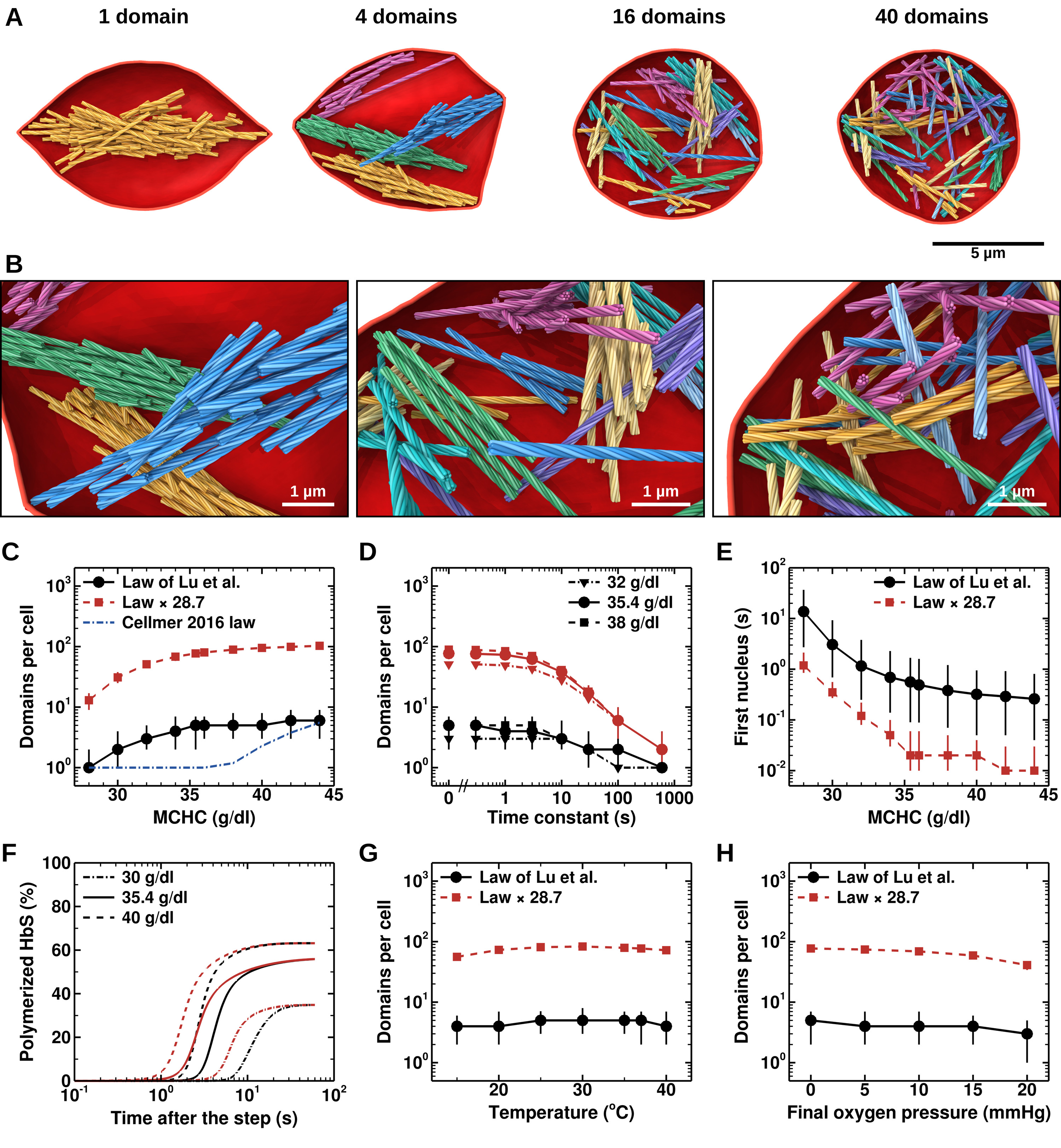}
\caption{\textbf{Polymer domains in one cell.} (A) Simulated cells with 1, 4, 16 and 40 domains, colored by domain (eight colors repeat; side-fiber rate 2.3 per \si{\micro\meter} and s; 240 \si{\micro\meter} of chain). Scale bar 5 \si{\micro\meter}.
(B) Inside the cells with 4, 16 and 40 domains. The near side of the membrane is taken away. Scale bars
1 \si{\micro\meter} at the depth of the image center.
(C to H) Kinetic model with the law of Lu et al.\ (black) and with the prefactor times 28.7 (red). (C) Domains per cell
against the hemoglobin concentration after a step to zero oxygen: median with 10th to 90th percentile of 1,000 cells.
Blue: cell volume over the volume per domain from the delay law of Cellmer et al.~\cite{cellmer2016}, at least one.
(D) Domains against the time constant of the oxygen loss at 32, 35.4 and 38 g/dl (step drawn apart, bars at 35.4 g/dl
only). (E) Time of the first nucleus. (F) Polymerized HbS (\% of the HbS of the cell) against
time at 30, 35.4 and 40 g/dl. (G) Domains against temperature and (H) against the final oxygen pressure at 35.4 g/dl. Cells of 90 fl with HbS 85.4\% and HbF 11.3\% at 37\,$^\circ$C unless the axis says otherwise.}
\label{fig:domains}
\end{figure}

A cell holds as many domains as nuclei form before its solution is used up. Figure~\ref{fig:domains}, A and B, shows what
this number means for the inside of a cell. With the same polymer a cell with 4 domains has 25 chains in a domain and a
cell with 40 domains has fewer than three. At 35.4~g/dl and after a step to zero
oxygen the published law gives 5 domains (median of 1,000 cells; 10th to 90th percentile 2 to 7) and the second case
gives 77 (67 to 87). With the concentration the median rises from 1 at 28~g/dl to 6 at 44~g/dl
with the law, and from 13 to 103 with the second case (Fig.~\ref{fig:domains}C). At 35.4~g/dl the first nucleus forms after 0.56~s with the law and after 0.02~s with the second case
(Fig.~\ref{fig:domains}E). The second time is two steps of the model (0.01~s). With steps of 0.005 and 0.002~s it is
0.025 and 0.026~s, and the number of domains stays at 77.

The speed of the oxygen loss matters more than the final pressure over the ranges tested (Fig.~\ref{fig:domains}, D and H). At 35.4~g/dl a time constant
of 10~s lowers the domains to 3 and 38. A time constant of 600~s lowers them to 1 and 2. Temperature between 15 and
40\,$^\circ$C leaves 4 to 5 domains with the law and 56 to 83 with the second case (Fig.~\ref{fig:domains}G). With a
final pressure of 20~mmHg in place of zero there are 3 and 41 domains (Fig.~\ref{fig:domains}H). The amount of polymer
hardly depends on the number of domains. After 60~s the polymerized HbS is 35, 56 and 63\% at 30, 35.4 and 40~g/dl in
both cases (Fig.~\ref{fig:domains}F).

The domain count is much lower with the delay law of Cellmer et al.~\cite{cellmer2016} and the volume per domain of
Christoph et al.~\cite{christoph2005}. It is 0.39 at 35.4~g/dl, which counts as one domain in a cell that sickles, and
it exceeds one from 38~g/dl on. This is an extrapolation, as the delay of the cell (0.093~s) lies two decades below the
delays that give the volume per domain. With the three descriptions one typical cell gets one, 5 or 77 domains. We take the number of domains as a free axis of the simulation below, and a later section places the two cases
on it.

\subsection*{A growing fiber bundle pushes the membrane}
\begin{figure}[!htbp]
\centering
\includegraphics[width=\textwidth]{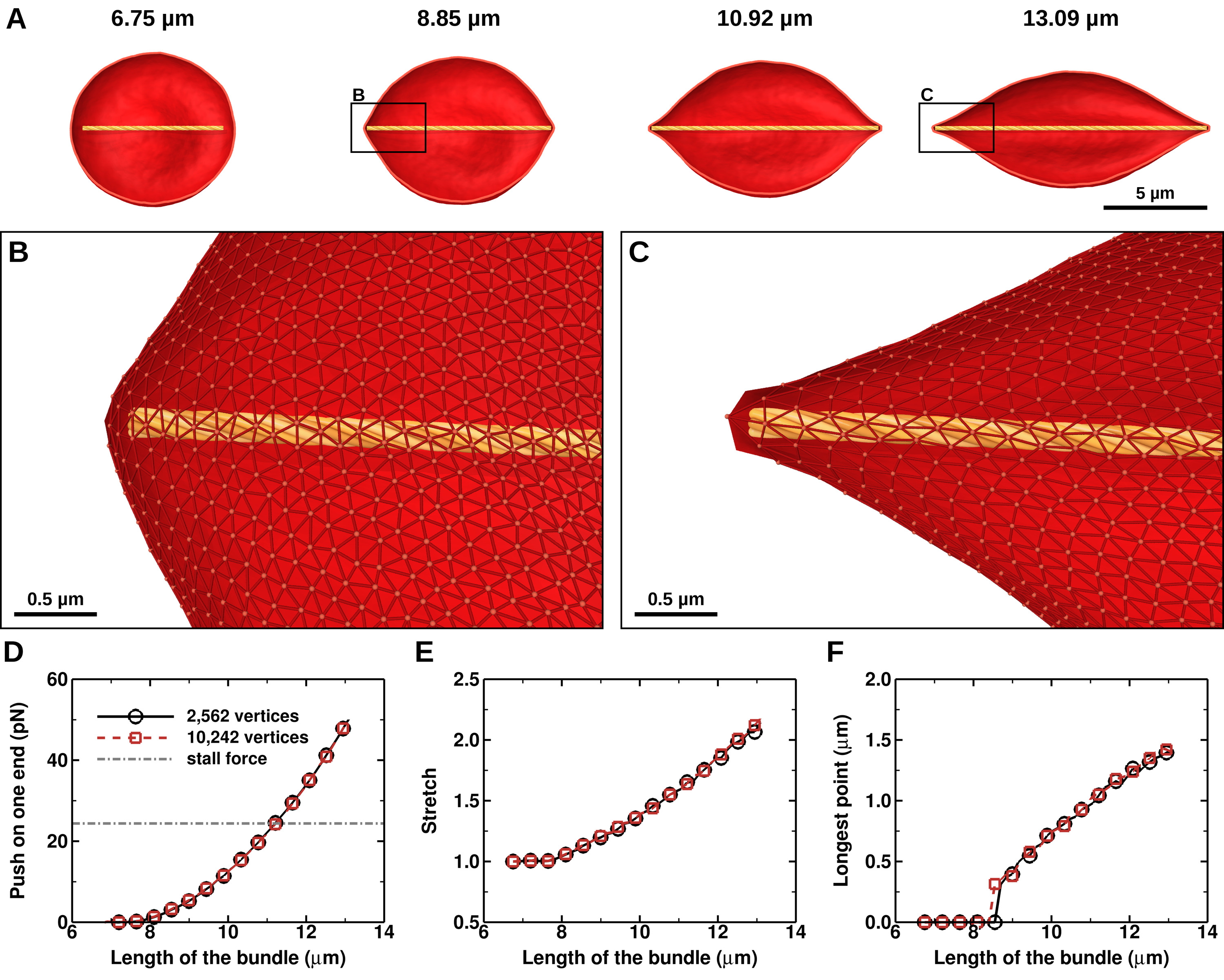}
\caption{\textbf{A growing fiber bundle pushes the membrane.} (A) One bundle grows on the long axis of a cell (mesh of
10,242 vertices). Chain length 6.75, 8.85, 10.92 and 13.09 \si{\micro\meter}. The boxes mark B and C. Scale bar
5 \si{\micro\meter}. (B and C) Growing end at 8.85 and 13.09 \si{\micro\meter}. The membrane covers the tip closely. Scale
bar 0.5 \si{\micro\meter} at the depth of the tip. (D) Push of the membrane on one end, (E) stretch of the cell and (F)
longest point against the length of the bundle for 2,562 and 10,242 vertices. Gray line in (D): stall force of 24.4 pN of the shape map. The bundle of this figure has a stall force of 950 pN, which the
push never reaches.}
\label{fig:push}
\end{figure}

We first grow one bundle on the long axis of a cell (Fig.~\ref{fig:push}A). The bundle is 6.6~\si{\micro\meter} long at
the start and grows at both ends. It first touches the membrane when its chain is 7.8 to 8.1~\si{\micro\meter} long. The
cell then lengthens with the chain and is always about 0.3~\si{\micro\meter} longer than it. The push of the membrane
on one end rises with the stretch. It is 5.3, 13 and 23~pN at stretches of 1.2, 1.4 and 1.6. Two tips rise out of the
cell (Fig.~\ref{fig:push}, B and C). At a chain length of 13.1~\si{\micro\meter} the cell has stretched 2.1 to 2.2 times and its points are
1.4~\si{\micro\meter} long. The push is then 50~pN, which is 17\% of the buckling load of the bundle at this length.
The bundle stays straight. A mesh of 10,242 vertices gives nearly the same cell and the same push
(Fig.~\ref{fig:push}, D to F). So the mesh of 2,562 vertices resolves the tip well enough for the shape.

The membrane and the fiber are held apart by a contact between each bead and each triangle of the mesh, and the push
slows the growth. An end grows at $v\exp(-F/F_0)$ with the load $F$ on it~\cite{hill1981microfilament} and a stall
force $F_0$ of 24.4~pN. At $F_0$ the speed has fallen to 37\%, and an end whose load passes 114~pN stops for good. The stall force is set by hand. Its value is the push that the membrane gives a bundle end when
the cell is stretched 1.65 times, at about 11~\si{\micro\meter} of chain. In a ratchet~\cite{peskin1993} the force that enters in this way is $k_BT/\delta$
with $\delta=0.45$~nm of fiber per molecule. This is 9.5~pN for one fiber and 0.95~nN for 100 coupled fibers, so $F_0$ stands for about 2.6 fibers. No measurement of the stall force of a
bundle exists. Section~S3 shows how the contact holds a fiber and what happens without it (fig.~S5, tables~S3 and~S4).

\subsection*{Growth speed sets the time of the change}
\begin{figure}[!htbp]
\centering
\includegraphics[width=\textwidth]{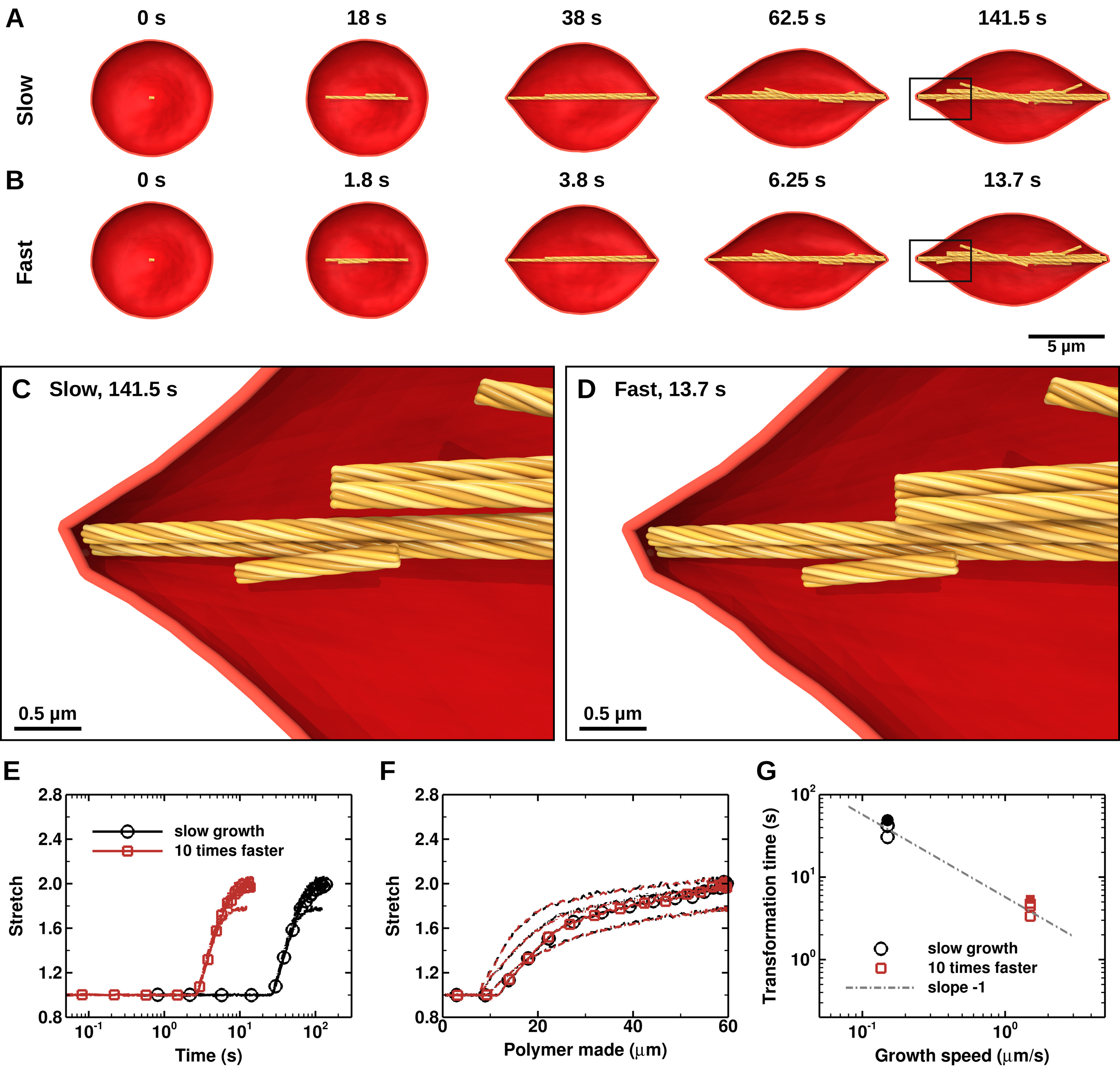}
\caption{\textbf{Growth speed sets the time of the change.} One domain grows at 0.15 \si{\micro\meter} per s (slow) and
ten times faster (fast) with side-fiber rates of 0.0125 and 0.125 per \si{\micro\meter} and s. The first chain starts in the middle of the cell. (A) Slow: 0, 18, 38, 62.5 and 141.5 s. (B) Fast: 0, 1.8, 3.8, 6.25 and 13.7 s. Frames in a column have equal polymer (0, 7.3, 18, 36 and 60 \si{\micro\meter} of chain). Scale bar 5 \si{\micro\meter}. (C and D)
The left tips of the last frames (boxes in A and B), cut open. Scale bars 0.5 \si{\micro\meter} at the depth of the tip. (E) Stretch
against time for the start in the middle (solid line with symbols) and three random starts (dashed, dash-dotted and dash-dot-dotted lines). (F) The same against the polymer made. (G)
Transformation time (10 to 90\% of the change of the stretch) against the growth speed (filled symbols: start in the middle). The line has slope $-1$.}
\label{fig:speed}
\end{figure}

We grew the same cell twice, once slow and once ten times faster (Fig.~\ref{fig:speed}). The slow case has a growth
speed of 0.15~\si{\micro\meter} per s and a side-fiber rate of 0.0125 per \si{\micro\meter} and s. The fast case
multiplies both by ten. Both have one domain and 60~\si{\micro\meter} of chain. We ran three random starts and one start in the middle of the cell (section~S8). At equal polymer the cells
look alike, and so do the chains that hold up a tip (Fig.~\ref{fig:speed}, A to D, drawn for the start in the middle). The curves of the stretch lie apart in time and nearly on one another against the polymer made
(Fig.~\ref{fig:speed}, E and F). The stretch at the end is 2.04, 1.77, 1.99 and 1.98 (slow, the last value for the start in the middle) and 2.05, 1.78, 1.99 and 2.01 (fast). The
means of the three random starts differ by 0.011 in the stretch and by 0.034~\si{\micro\meter} in the longest point. The time that the cell takes
differs. The transformation time, from 10 to 90\% of the change of the stretch, is 42, 31, 42 and 49~s in the slow case
and 4.4, 3.4, 4.8 and 5.4~s in the fast case. The speeds differ ten times and the transformation times 8.8 to 9.4 times in the four pairs (Fig.~\ref{fig:speed}G; the line has slope
$-1$).

This follows from how the simulation grows the fibers. A cycle adds at most 0.075~\si{\micro\meter} to an end and gives
the membrane the same number of steps. So a change of the speed at a fixed ratio of side fibers to growth changes the
time of a cycle and nothing else. The runs show that the stall, the side fibers at random places and the pool (the polymer that a cell can make) keep it
this way. For a real membrane it holds only as long as the growth is slow against the time in which the membrane
relaxes (Discussion, section~S6, figs.~S6 and~S7).

\subsection*{Domains and side fibers set the shape}
\begin{figure}[!htbp]
\centering
\includegraphics[width=\textwidth]{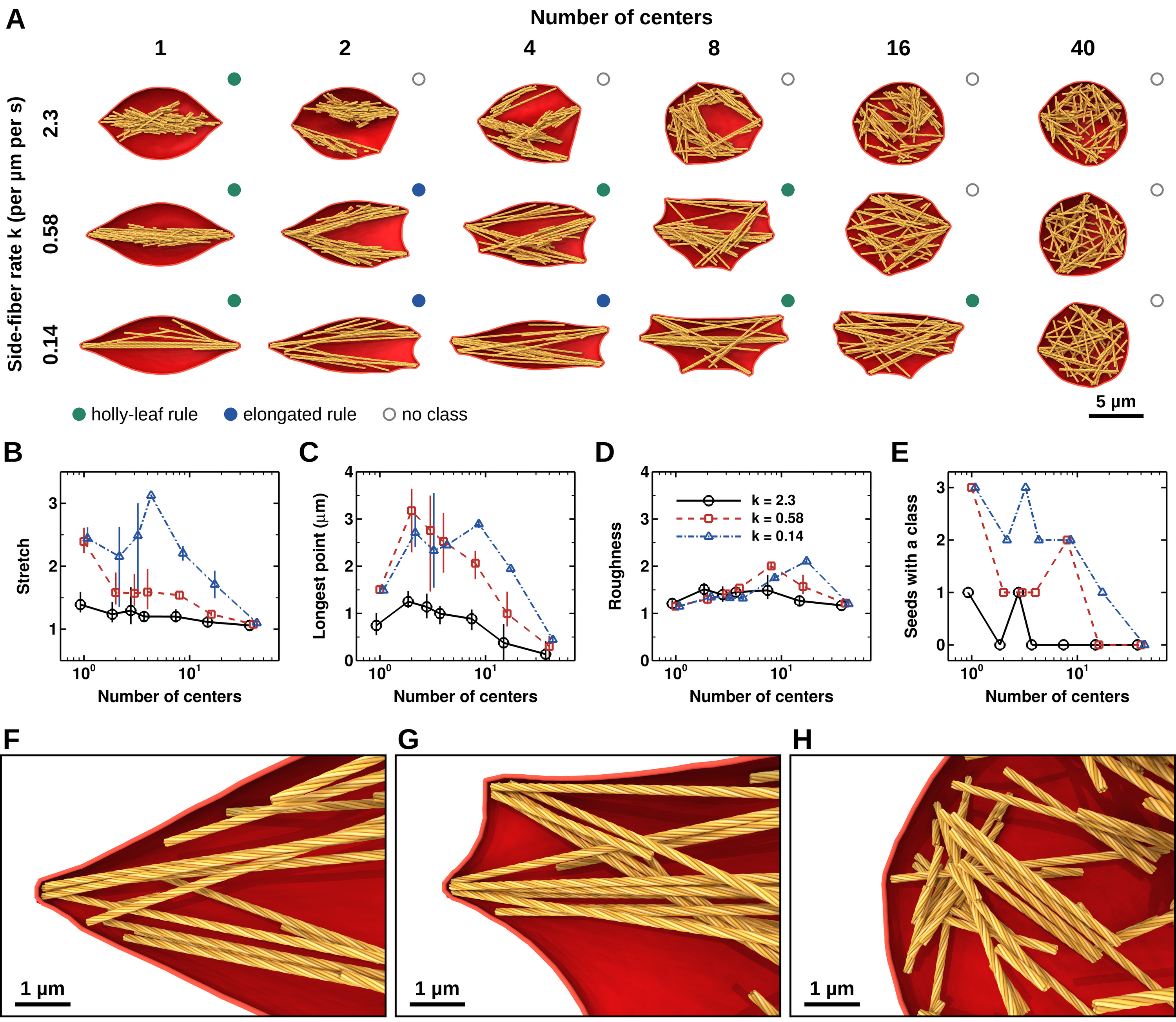}
\caption{\textbf{Number of domains and side fibers set the shape.} (A) Simulated cells with 1, 2, 4, 8, 16 and 40 centers
of domains (columns) and three side-fiber rates (rows), pool 240 \si{\micro\meter} of chain, growth speed
5 \si{\micro\meter} per s, seed 2 (10 of these 18 cells pass a class rule; with seeds 1 and 3 it is 3 and 5). Dots: the class rule that the cell passes (green: holly-leaf rule; blue: elongated rule;
open: none). A spindle with two tips and two flanks has four points and passes the holly-leaf rule. Scale bar
5 \si{\micro\meter}. (B) Stretch, (C) longest point and (D) roughness over the number of centers: mean of three seeds with
the range (the symbols of the three rates are shifted sideways). Runs that leave 3\% of the starting area or volume are left out of the means (three runs at $k=0.14$). (E) Number
of seeds that pass a class rule. (F to H) Inside three cells of (A). The part of the membrane that faces the viewer is
taken away. (F) Tip of the cell with 2 centers at $k=0.14$. (G) Points of the cell with 8 centers at $k=0.14$. (H) Cell
with 16 centers at $k=2.3$. Scale bars 1 \si{\micro\meter} at the depth of the image center.}
\label{fig:map}
\end{figure}

The three other numbers change the shape. Figure~\ref{fig:map}A shows cells with 1 to 40 domains and three side-fiber
rates, each with the same pool of 240~\si{\micro\meter} of chain and a growth speed of 5~\si{\micro\meter} per s. In the
simulation the branching depends on the ratio $k/v$ at a given growth per cycle, so the three rates (2.3, 0.575 and 0.144 per \si{\micro\meter} and
s) are ratios of 0.46, 0.115 and 0.029 per \si{\micro\meter\squared}. Movies S2 and S3 show the growth of the polymer in two of
these cells (8 and 40 centers at $k=0.575$). Movie S1 shows the cell with one center and the first chain in the middle (section~S8).

With one domain the cell becomes a spindle. Its mean stretch over three seeds is 1.4 at the highest rate and 2.4 at the
two lower ones (Fig.~\ref{fig:map}B). At the highest rate the polymer of a cell with one domain is in 106 chains of
2.3~\si{\micro\meter} on average. At the lowest rate it is in 8 chains of 7.6~\si{\micro\meter}. The cells then stop
at the time limit of the run with 63~\si{\micro\meter} of chain, a quarter of the pool. At the two lower rates the chain made rises with the number of centers
(at the lowest rate 23 to 86~\si{\micro\meter} with one center and 239~\si{\micro\meter} with 40, table~S9). So only the highest rate compares cells at equal polymer. With two to eight domains
the points are longest, 0.9 to 1.3~\si{\micro\meter} at the highest rate and 2.1 to 3.2~\si{\micro\meter} at the two lower
ones (Fig.~\ref{fig:map}C). Cells with eight domains have four to six points at the two lower rates. With 16 domains the cells are less
stretched (1.1 to 1.7), and with 40 domains they stay round (1.06 to 1.10) at every rate. The roughness of the membrane is
largest at 8 domains with $k=0.575$ (2.0) and at 16 domains with $k=0.144$ (2.1; Fig.~\ref{fig:map}D). So the stretch is larger with fewer side fibers and falls when a cell has many domains. At the lowest rate it is largest with four domains (3.1, two runs).

The amount of polymer changes the shape too (table~S9). At $k=2.3$ the mean stretch of a cell with one domain is 1.07,
1.23, 1.39 and 1.69 with 60, 120, 240 and 600~\si{\micro\meter} of chain. With 40 domains it is 1.00, 1.02, 1.06 and
1.19, and with 600~\si{\micro\meter} this cell has four points. From 120~\si{\micro\meter} on the cell with one domain is
the most stretched and the cell with 40 domains the least.

Close-ups show what the chains do (Fig.~\ref{fig:map}, F to H). The two cells at the lowest rate, with 2 and 8 domains,
hold 17 and 27 chains in the last frame with a mean length of 8.2 and 7.5~\si{\micro\meter}. Most chain ends (82 and 74\%) lie within
0.4~\si{\micro\meter} of the membrane, and several chains push the same point. The cell with 16 domains at the highest
rate holds 107 chains with a mean length of 2.2~\si{\micro\meter}. Half of their ends are that close to the membrane, and
they are spread over the whole cell.

We classed the cells with fixed rules on their shape (section~S7). A cell is holly leaf when it is stretched 1.5
times or more and has at least four points, two of them pointed ends, and elongated when it has at most three. A spindle
counts as a holly leaf because its two flanks are points too, so the rule does not tell a leaf from a spindle. At the
highest rate 19 of 21 cells have no class. At the two lower rates a rule holds for single seeds with one to eight domains and for one seed with 16 domains
(Fig.~\ref{fig:map}E). All three seeds agree on a named class only with one domain. The granular rule holds for none of
the 168 cells of the whole grid, and no cell that passes the checks is bent. The granular class asks for a roughness at least three times that of the first frame. The roughness of a simulated cell depends on the
number of steps that the membrane gets per cycle (fig.~S6). So we do not claim a granular cell.

\subsection*{Kinetic conditions on the shape map}
\begin{figure}[!htbp]
\centering
\includegraphics[width=\textwidth]{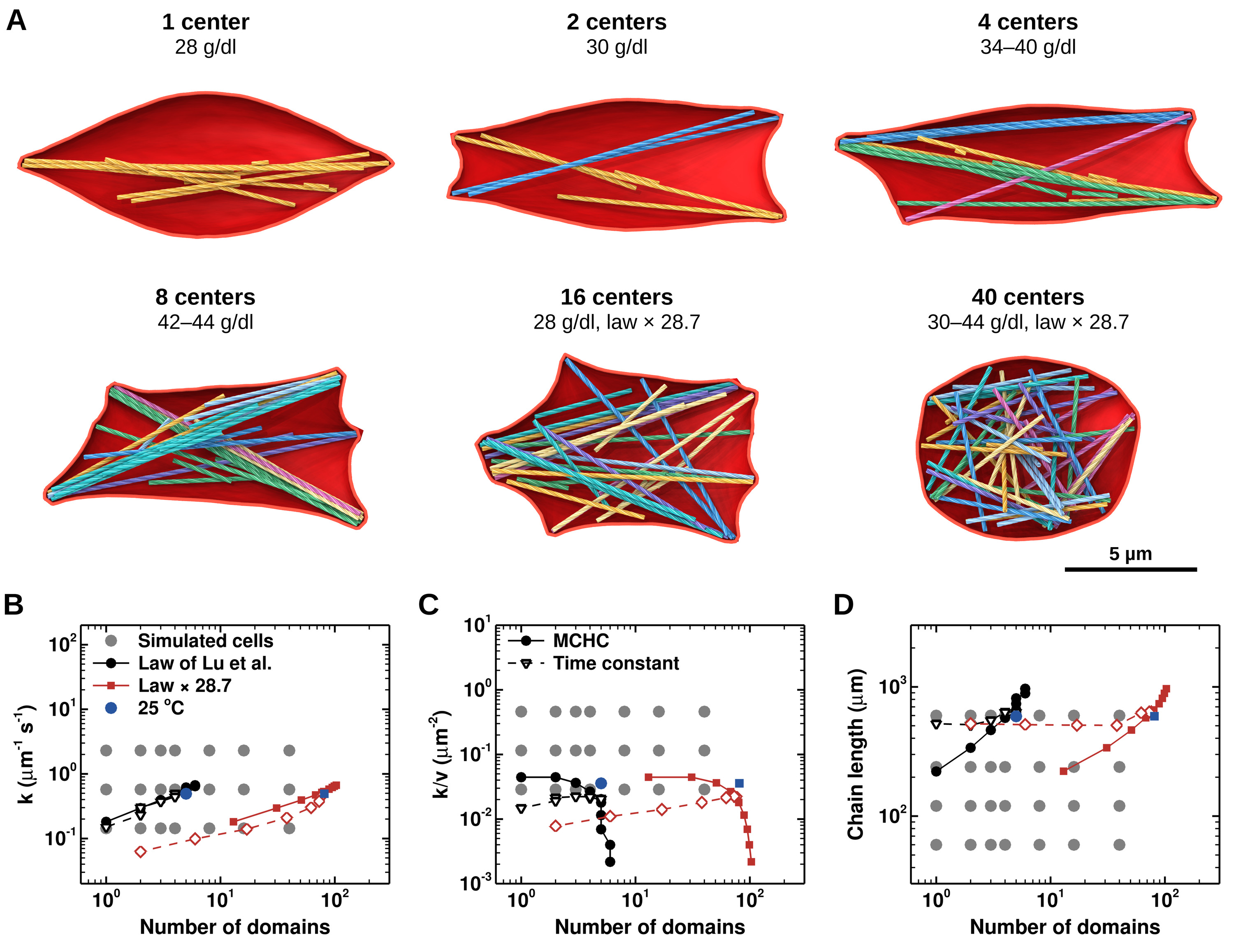}
\caption{\textbf{Kinetic conditions on the shape map.} (A) Simulated cells for conditions of the model. Each cell has the nearest number of centers of the grid (on a logarithmic scale), at the lowest side-fiber rate (0.14 per
\si{\micro\meter} and s) and a pool of 240 \si{\micro\meter}. One seed is shown for each (from 1 to 40 centers seeds 1, 3, 3, 1, 1 and 1), one that passes the checks and is not the seed of Fig.~\ref{fig:map}A. From 1 to 40 centers the cells hold 80, 53, 125, 208, 228
and 239 \si{\micro\meter} of chain, and most conditions make more (D). Labels:
number of centers of the cell and the concentration after a step to zero oxygen. ``law $\times$ 28.7'': second case.
Scale bar 5 \si{\micro\meter}. (B) Side-fiber rate $k$ at the first nucleus against the number of domains. (C) The
same with $k$ over the growth speed $v$. (D) Chain length that each condition makes. Gray: the simulated cells (1, 2,
3, 4, 8, 16 and 40 centers; $k$ of 2.3, 0.575 and 0.144; pools of 60 to 600 \si{\micro\meter}). Black: law of Lu et al.
Red: law $\times$ 28.7. Filled symbols and solid lines: 28 to 44 g/dl after a step. Open symbols and dashed lines: time
constants of 0.3 to 600 s at 35.4 g/dl. Blue: 25\,$^\circ$C (circle: law; square: law $\times$ 28.7).}
\label{fig:conditions}
\end{figure}

Figure~\ref{fig:conditions} places the conditions of Fig.~\ref{fig:domains} on the axes of the simulated cells (table~S7). Each
condition gives a number of domains, a rate $k$, a speed $v$ and a length of chain. The 36 conditions that are drawn
span 1 to 103 domains. Their rates $k$ are 0.06 to 0.67 per \si{\micro\meter} and s (Fig.~\ref{fig:conditions}B) and their speeds $v$ are 4 to 306
\si{\micro\meter} per s. The simulated cells were grown at 5~\si{\micro\meter} per s. The branching goes with $k/v$, so
Fig.~\ref{fig:conditions}C is the one to compare with the grid. The conditions lie between 0.002 and 0.044 per \si{\micro\meter\squared}, and 28
of 36 lie below the lowest row of the grid (0.029). Most of these conditions would therefore grow less branched than the lowest row, and the grid bounds them from above only.

The renders show what the map then gives (Fig.~\ref{fig:conditions}A). We took the simulated cells with the nearest number of domains (on a logarithmic scale) at the lowest rate and a pool of
240~\si{\micro\meter}. They stand for the number of domains only. Five of the six end at the time limit, and the cells
hold 53 to 239~\si{\micro\meter} of chain where their conditions make 222 to 967~\si{\micro\meter} (Fig.~\ref{fig:conditions}D). Runs with
600~\si{\micro\meter} at this rate and 8 to 40 domains fail the area and volume check (section~S8 and table~S10). With the published law the cells hold 1 to 6 domains, and the
nearest cells are spindles and stretched cells with points. After a step the second case has 13 to 103 domains (2 to 76 when the oxygen falls with a time constant). Its cells in
panel A have 16 and 40 centers. The cell with 16 is stretched 1.5 times (1.9 in another seed) and has five points, and the cell with 40 is round
(stretch 1.1). Of its 18 conditions 12 hold more domains than the largest number of centers in the grid, and the cell with 40 centers stands for them too. The shapes of Corbett
et al.~\cite{corbett1995} follow the same order: sickle and holly-leaf cells have few domains and compact cells have
many. The law gives few domains at every concentration, and the nearest simulated cells are stretched. The second case at 35.4~g/dl gives many domains
and, at 240~\si{\micro\meter} of chain, a round cell. Which number is right for a cell is a question for the nucleation rate (Fig.~\ref{fig:kinetics}).

\subsection*{Repeated deoxygenation}
Cells that are deoxygenated again and again sickle sooner. Du and Dao cycled cells of six patients between 20\% and 2\%
oxygen at 37\,$^\circ$C, 4~min of low and 2~min of high oxygen in each cycle~\cite{du2019cycles}. The mean delay of 60
cells fell from 69 to 59~s over five cycles, and that of 134 cells fell from 79 to 52~s. The time of the shape change
rose from 5.3 to 6.2~s. The mean shape factors did not change, but a single cell took a new shape in each cycle. The authors name undissolved polymer as the
likely reason for the shorter delay. A cycle of the model starts with the polymer that the cycle before left over. We ask how
much is left and what its fibers do. Each domain is followed through the melting.
The model melts every fiber at its ends at the speed of growth in the reverse direction. A factor $m$ (the melting factor) multiplies this
speed. We use the second case, and 1,000 cells with concentrations as in a population (35.4 $\pm$ 3.9~g/dl). We count the domains in two limits,
without fusion of domains or breaking of fibers (tables~S11 and~S12). The fibers that are left stay together in their domain, or they drift apart and each of them is a domain of its own.
Polymer and delay are the same in both. Every model result of this section is a hypothesis.

\begin{figure}[!htbp]
\centering
\includegraphics[width=\textwidth]{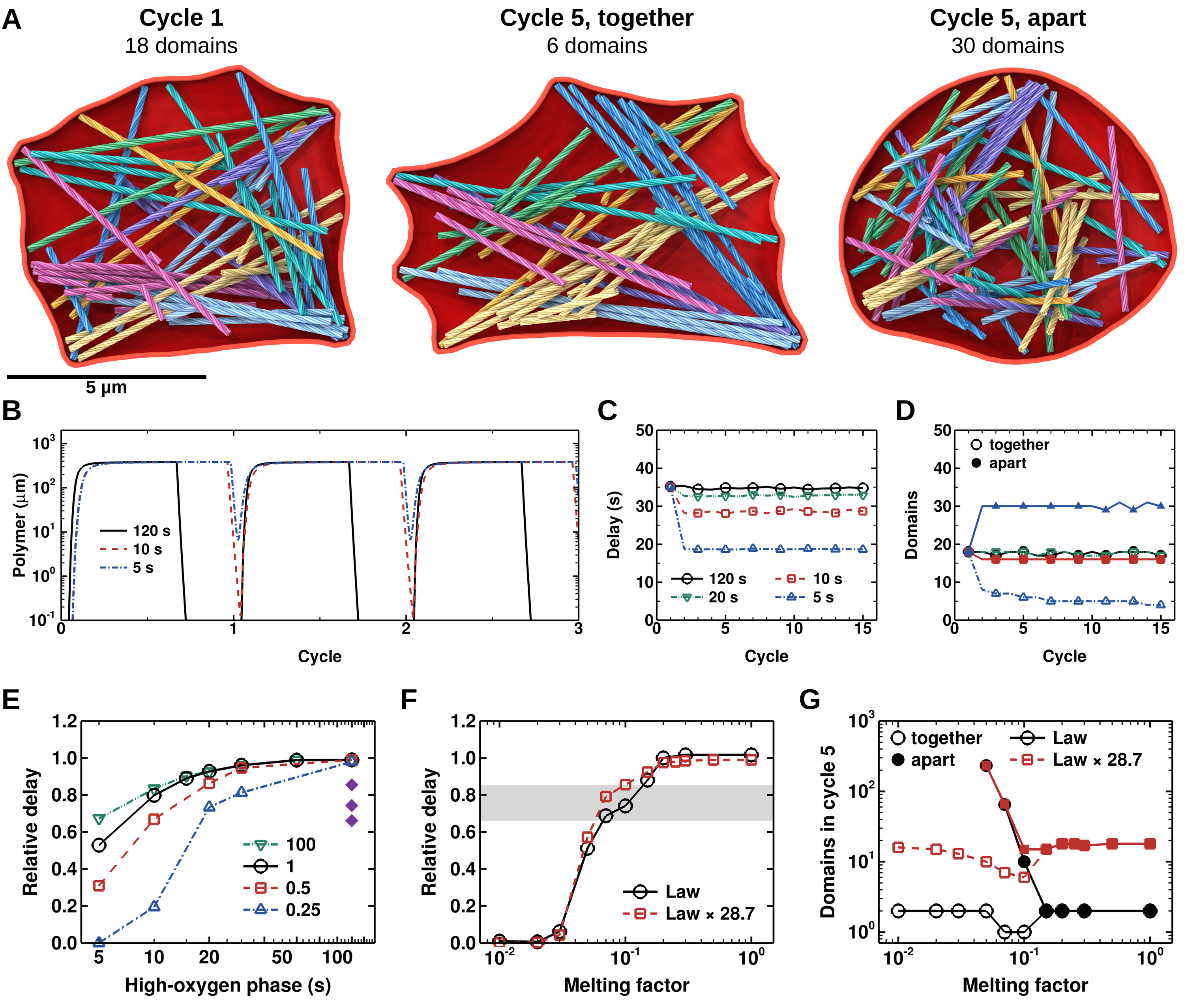}
\caption{\textbf{Repeated deoxygenation in the kinetic model.} Population of 1,000 cells (law $\times$ 28.7; 35.4 $\pm$ 3.9 g/dl;
240 s of 2\% oxygen and a high-oxygen phase of 5 to 120 s at 37\,$^\circ$C). (A) Simulated cells that stand for the
number of domains in cycle 1 and in cycle 5 with a high-oxygen phase of 5 s, together and apart (18, 6 and 30 domains; cells with 16, 8 and 40 centers at $k=0.575$ and a pool of 240 \si{\micro\meter}, colored by domain, eight colors repeat).
No cycle is simulated. Scale bar 5 \si{\micro\meter}. (B) Mean polymer per cell (as chain length)
against the cycle for high-oxygen phases of 120, 10 and 5 s. (C) Mean delay of sickled cells, counted after the polymer
has reached its minimum, and (D) median number of domains against the cycle for high-oxygen phases of 120, 20, 10 and 5 s
(symbols of C). Open symbols: the fibers that are left stay together. Filled symbols: they drift apart (10 and 5 s). (E) Delay of cycle 5 over that of cycle 1 against the high-oxygen phase for melting factors 0.25, 0.5 and 1
and for a factor of 100 (nearly all polymer melts and the oxygen acts alone). Diamonds: published ratios for 2 min of
high oxygen (0.86, 0.74 and 0.66)~\cite{du2019cycles}. (F) The same ratio at 120 s against the melting factor for the
published law and for the law $\times$ 28.7. Gray: published range 0.66 to 0.86. (G) Median number of domains in cycle 5
against the melting factor at 120 s (open symbols: together; filled symbols: apart, for factors of 0.05 and more).}
\label{fig:cycles}
\end{figure}

In the first cycle the model gives a delay of 35~s (40~s with the law). This is about half of the measured 69 and 79~s, so we compare ratios only.
At the published protocol the model leaves nothing (Fig.~\ref{fig:cycles}B). At a melting factor of 1 the delay stays at
34 to 35~s and the number of domains at 17 or 18 over 15 cycles. A shorter high-oxygen phase shortens the delay
(Fig.~\ref{fig:cycles}C), but most of this comes from the oxygen. The oxygen follows the gas with a time constant of
11~s. After 10~s of high oxygen it has come back to 97 of 152~mmHg, and the next low phase starts closer to the
point where the solution is supersaturated. A control in which the polymer melts at once (factor 100) shows this part
alone (Fig.~\ref{fig:cycles}E). At 20~s the delay falls by 7\%, the same as in the control. At 10~s it falls by
20\%, and by 17\% in the control. At 5~s it falls by 47\%, and by 33\% in the control.

Polymer that is left at the gas switch melts on while the oxygen falls. The 84 fibers that are left after 10~s of high oxygen
are gone before the solution is supersaturated again in four of five cells, and the others keep one domain. After 5~s about 770 fibers are left at the switch and 27 at the minimum, 8~s later. The delay falls to 19~s (Fig.~\ref{fig:cycles}C).
The fibers that are left grow first and use up the supersaturation, so fewer new domains form (one in the median cell). The number of
domains falls from 18 to 4 over 15 cycles if the fibers stay together and rises to 30 from cycle 2 on if they drift apart
(Fig.~\ref{fig:cycles}D). The time from 10 to 90\% of the polymer is then 28.5~s in place of 25~s.

Two minutes of high oxygen bring the oxygen back, so in the model only leftover polymer can shorten the delay in the
published protocol. Figure~\ref{fig:cycles}F compares the model with the published ratio of the
delay of cycle five to that of cycle one, 0.66 to 0.86 in three comparisons. The second case crosses the
published values when the melting is 10 to 17 times slower (factor 0.057 to 0.10) and the published law at
7 to 15 times (0.067 to 0.14). The median cell of the second case then keeps about 10 to 160 fibers
through the minimum. Its domains fall from 18 to between 6 and 9 if the fibers stay together, and there are about 16 to 160 if they drift apart (Fig.~\ref{fig:cycles}G; interpolated). The time in which the cell makes its polymer gets longer by 12 to 25\%. The published time of the shape change, another quantity, rose by 17\%, which the authors trace to newly sickled cells.

The shape map then has two answers for the second case (Fig.~\ref{fig:cycles}A). From 18 domains fewer domains give longer points and more domains a rounder cell.
With the law the number falls from 2 to 1 if the fibers stay together, and one domain has shorter points than two (table~S9).
No cycle has been simulated. The cells in Fig.~\ref{fig:cycles}A only stand for the number of domains. In the experiment the place where a cell starts to
deform and its final shape change from cycle to cycle~\cite{du2019cycles}. Domains that stay in place would tend to repeat the shape. The authors relate the new shapes
to random branching. Cells sickled by light at 27\,$^\circ$C deformed along the same axis in every cycle~\cite{coletta1988} (section~S10). So this does not decide between the two limits. The test would be to count the domains and to follow the shape of one cell.
In the model a cell that keeps polymer also takes longer to form it. A shorter delay alone does not show that polymer was kept. The
high-oxygen phase has to bring the oxygen back, and the cell must not have lost water (section~S10).

\subsection*{Simulated cells beside cells of the experiment}
\begin{figure}[!htbp]
\centering
\includegraphics[width=\textwidth]{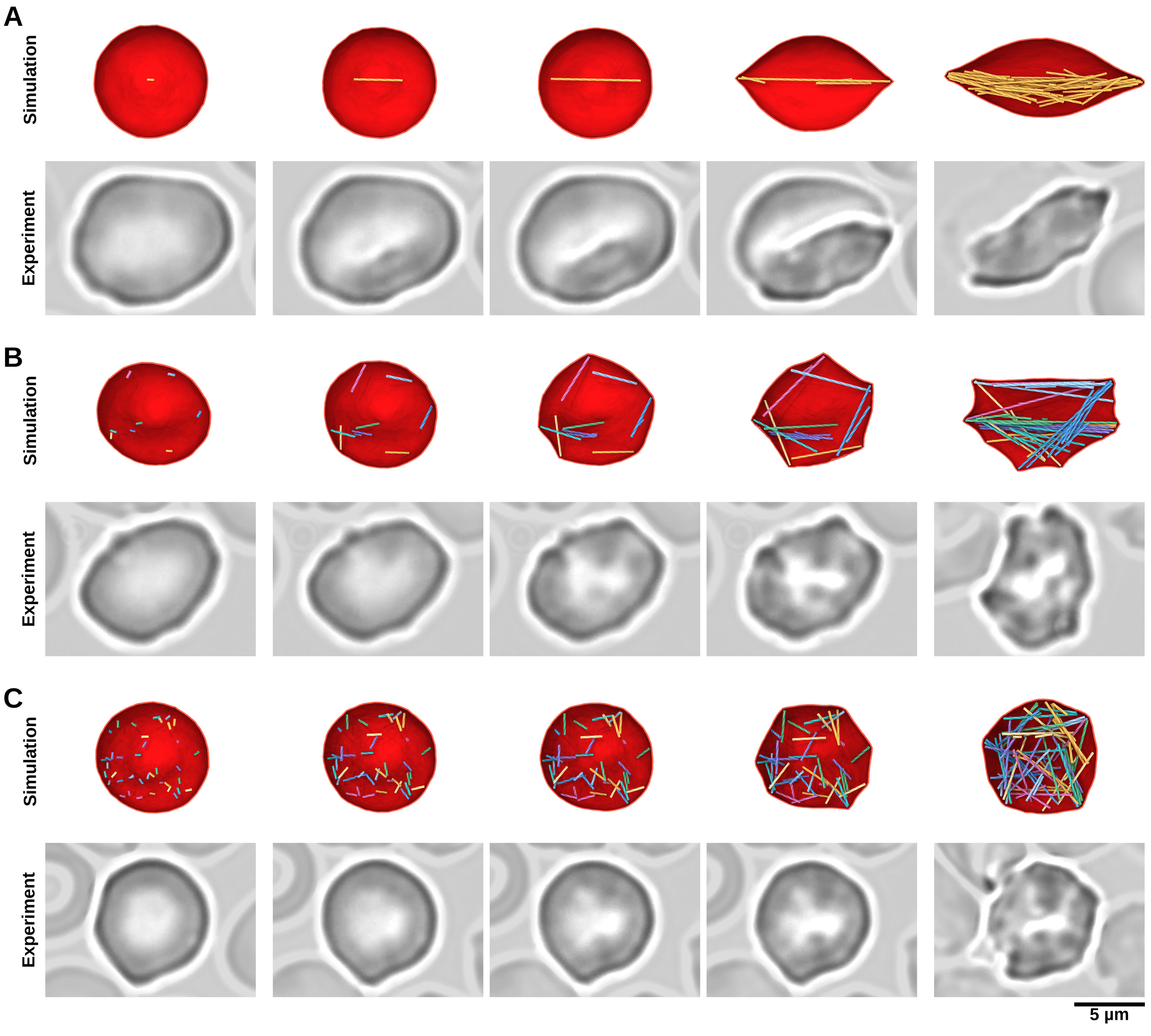}
\caption{\textbf{Simulated cells beside cells of the experiment.} In each pair of rows a simulated cell (top) is set
beside a cell of the experiment (bottom). (A) One domain (movie S1) and a cell that changes late. (B) Eight domains
(movie S2) and a cell that changes early. (C) Forty domains (movie S3) and a cell that changes early. Simulation:
frames at 0.015, 0.315, 0.615, 1.215 and 2.985~s (A), 0.015, 0.165, 0.315, 0.615 and 2.985~s (B) and 0.015, 0.075,
0.135, 0.255 and 1.965~s (C) after the chains start to grow, at a growth speed of 5~\si{\micro\meter} per s. The near
side of the membrane is taken away. Experiment: bright-field frames 1~s before and 39, 40, 44 and 120~s (A), 8.25,
8.5, 8.75 and 120~s (B) and 10.25, 10.5, 10.75 and 120~s (C) after the gas is switched to 2\% oxygen, at room
temperature. The three cells come from two fields of one blood sample of a patient with sickle cell disease and were
picked by eye. Outside the outline of each cell the contrast is reduced to 30\% (Materials and Methods). The frames
without this step are in fig.~S9. Every frame is 15 by 11~\si{\micro\meter} and drawn at one scale, for the simulation
at the depth of the cell center. Scale bar 5~\si{\micro\meter}.}
\label{fig:exp}
\end{figure}

Figure~\ref{fig:exp} sets three simulated cells beside three cells of the experiment. The cells of the experiment come
from one blood sample of a patient with sickle cell disease. They lie on the glass of a microfluidic device, and at
time zero the gas above them is switched to 2\% oxygen (Materials and Methods). All cells of a field get the same gas.
They differ in when they change and in how.

In Fig.~\ref{fig:exp}A one domain grows from the middle of the simulated cell along one axis and stretches the cell
into a long shape with two points (movie S1). The cell of the experiment changes late and from one place. A dark line
appears along its long axis at 39~s. The change spreads over a few seconds, and at 120~s the cell is long and pointed.
In Fig.~\ref{fig:exp}B eight domains grow at the same time and the simulated cell gets several points (movie S2). In
the cell of the experiment a texture appears all over the cell between 8.25 and 8.75~s. At 120~s the cell is rough and
its outline is uneven. In Fig.~\ref{fig:exp}C forty short domains fill the simulated cell and it stays round (movie
S3). The cell of the experiment changes all over between 10.25 and 10.75~s and stays nearly round. The frames of these
cells and of the cell of Fig.~\ref{fig:overview}A without the fading of the neighboring cells are in fig.~S9, with two
more cells that change late.

The model gives the same order for cells that differ in their hemoglobin concentration. A higher concentration gives
an earlier first nucleus and more domains (Fig.~\ref{fig:domains}, C and E). Many domains that start at about the same
time change a cell all over at once, and one domain changes it from one place. On the shape map few domains give long
pointed cells and forty give a round cell (Fig.~\ref{fig:map}). The simulated cells with many domains are smooth and
not granular (Discussion). The two clocks differ. The clock of the simulation starts when the chains start to grow, and
the growth speed sets its time scale (Fig.~\ref{fig:speed}). The clock of the experiment starts at the switch of the
gas. Its delays also depend on how fast the oxygen falls in the device, which we did not measure. Bright-field images
do not show the domains, and we do not know the concentration of a single cell. So the pairs compare the course of the
change and the final shape, not the times or the number of domains. The cells of the experiment and the pairs were
picked by eye, and we did not count shapes in the whole fields.

\section*{Discussion}
The calculation connects the oxygen history of a red cell with its shape. The number of domains, the ratio of the side-fiber rate to the growth speed and the amount of polymer set the shape. At a fixed ratio of the two rates the growth speed sets the time of the change and leaves the shape nearly the same as long
as the membrane can relax between growth steps. No shape enters the simulation. The number of domains is an input, and the model gives it for each oxygen history.

The order of the shapes agrees with experiments. Corbett et al.\ found sickle and holly-leaf cells with one or a few
domains and compact cells with many domains, and the number rose with the hemoglobin
concentration~\cite{corbett1995}. Kaul and Xue found that a fast loss of oxygen gives mostly granular cells and a slow
one gives the typical sickle and holly-leaf cells~\cite{kaul1991}. In our videos the cells that change early become granular
all over within half a second, and the cells that change late start at one place and then stretch or bend
(Fig.~\ref{fig:exp} and fig.~S9). The simulated cell with one domain changes from one place, and those with many
domains change all over (Fig.~\ref{fig:exp}). The simulation gives long pointed cells for few
domains, cells with three to six points for several and round cells for forty (at 240~\si{\micro\meter} of chain). The model gives fewer domains when the oxygen is
lost slowly (1 in place of 5 with the published law and 2 in place of 77 with the second case). This is the direction
of the experiment. Only the second case reaches many domains after a fast loss. Two things do not agree. The map has
no granular cell and no bent crescent. A cell with 40 domains and 240~\si{\micro\meter} of chain is round and smooth here, and a granular cell has
bumps~\cite{kaul1991}. With 600~\si{\micro\meter} it has four points and is still no granular cell by our rule. In separate runs soft straight bundles buckle into half-moons and at most just reach our limits of a crescent. Classic sickles appear there only when the bundles have a curved rest shape that we put in as Lei and Karniadakis did~\cite{lei2012predicting} (section~S11). So we compare the order of the shapes and not their detail.

The number of domains is the weak link. Over the measured range of supersaturation the published law for the nucleation
rate lies 1.5 to 7.8 decades (medians of the series) below one set of measurements~\cite{galkin2004,galkin2007}. At the supersaturation where
domains have been counted it lies 3.6 to 6.8 decades above a second set~\cite{christoph2005}. The two sets cannot both be
represented by one prefactor, and we do not know whether the second set counts every nucleus. The authors of the second set state that counted
domains form at a rate more than ten times below the nucleation rate~\cite{christoph2005}, so a nucleus need not become
a domain that is seen. Most conditions of this paper lie at supersaturations above all of these data. With the published law, with the prefactor times 28.7 and
with the delay law of Cellmer et al.~\cite{cellmer2016} a typical cell gets 5, 77 and one domain. The shape differs
between these three, and only a count of domains in cells with known concentration and oxygen history can decide.

The result fits what earlier simulations found with the polymer put in by hand. Lei and Karniadakis grew one domain
per cell and found the final shape set mainly by the angular width of the domain~\cite{lei2012predicting}. Here the
width comes from the side fibers. The ratio of the side-fiber rate to the growth speed sets how many side fibers a domain
has when it reaches the membrane, and with it the spread of its fibers. A patient-specific simulation distorts the cell with an effective surface
tension~\cite{li2017patient} and does not grow fibers. Models of sickling that stop at
the delay or the amount of polymer~\cite{li2017kinetic,lu2019sickling,henry2020} give no shape. A cell simulation that
grows its own fibers adds the question of how many domains and how many side fibers.

The growth speed needs care. The simulation gives each growth step the same number of membrane steps at every speed, so the shape does not depend on
the speed. In the conditions of Fig.~\ref{fig:conditions} the fiber grows at 4 to 306
\si{\micro\meter} per s. A membrane that recovers in about 0.1~s~\cite{hochmuth1979} follows a tip
at up to about 0.6 to 0.75~\si{\micro\meter} per s. Above this speed it cannot relax between growth steps, and the shape may
depend on the speed. In the runs of the map (5~\si{\micro\meter} per s) the time that the simulation gives the membrane per growth step is 60 to
78 times the time of the growth, and in the two cases of Fig.~\ref{fig:speed} it is about 2 and 20 times (section~S6). So the finding belongs to slow growth. The fast case of Fig.~\ref{fig:speed}, the map and all 36 conditions lie above this limit, and the simulation cannot test whether a speed that outruns the membrane changes the shape.

Other limits are as follows. The membrane is healthy in every case, although sickled cells stiffen~\cite{itoh1995}. The
cell is empty of solvent, so recovery is underdamped and its clock gives no cell times. One chain stands for 100
fibers. A center and a side chain start with 100 fibers at once, although a nucleus makes one fiber. The bending stiffness of a bundle of 100 fibers is taken as full
coupling, as in earlier work~\cite{lei2012predicting,lu2017}, and bundles of more than seven fibers have not been
measured~\cite{wang2002}. Chains repel and do not attract, and nothing melts in the simulation. The stall force, the tilt of side fibers and the number of membrane steps per growth step were set by hand. Each case has three seeds, and the classes differ between seeds. At the two lower rates 64 of 84 runs stop at the time limit and use part of the pool. There the runs with a pool of 600~\si{\micro\meter} and 8 to 40 domains all fail
the area and volume check and are not used as cells. The roughness, the longest point and the circular factor
depend on the number of membrane steps per growth step and have not converged (fig.~S6). The missing granular class may depend on it too. The link rules take the rates at the first
nucleus, and most conditions have a ratio of side-fiber rate to speed below the lowest row of the map. The shape rules are ours,
and no published paper gives a numerical cut. They put a spindle with four points in the holly-leaf class.

For repeated deoxygenation the model gives a hypothesis. In its present form it leaves nothing after 2~min of high oxygen. To
shorten the delay as published~\cite{du2019cycles} the melting would have to be 7 to 17 times slower than the rule.
Single fibers of purified HbS shorten at 1.0 to 1.6~\si{\micro\meter} per s at room temperature with both ends counted~\cite{agarwal2002}, and
the rule gives 0.95 there. The same speed at 37\,$^\circ$C would be 0.3 to 0.45 of the rule in a cell, and at a factor of 0.3 nothing is left
after 2~min (table~S11). Fibers that break melt faster and a bundle may melt more slowly~\cite{wang2009}. Cells regain their deformability
several seconds after oxygen comes back~\cite{huang2003}. If melting is 7 to 17 times slower, fibers are left. The cell then moves to fewer domains
on the map if they stay in their domains, and it can move to more if they drift apart. The hypothesis can be tested by counting domains, by the shapes
of one cell, by the polymer left after a high-oxygen phase and by the time of the next polymerization.

Three measurements would settle the open points. The first is the number of domains in cells with known hemoglobin
concentration and oxygen history. The second is the nucleation rate at supersaturations between one and four. The third
is how a load slows a growing bundle. We have kept these inputs explicit, so that a new value changes the numbers of
the calculation and not its structure.

\section*{Materials and Methods}

\subsection*{Kinetic model}
The model follows one cell of fixed volume with a mean cell hemoglobin concentration (MCHC), fractions of HbS and fetal hemoglobin (HbF) and a temperature
$T$. All rate laws are those of Lu et al.~\cite{lu2019sickling}, whose sources are given there. The parameters are
in table~S1 and the derivations and changes in section~S1. The equations are these.

The saturation with oxygen follows the two-state model of Monod et al.~\cite{monod1965}. With $a=P/K_R$, oxygen
pressure $P$, $K_R=2.8$~mmHg, $L=9054$ and $c=0.014$
\begin{equation}
\Theta=\frac{a(1+a)^3+L c a(1+ca)^3}{(1+a)^4+L(1+ca)^4}.
\end{equation}
The deoxygenated hemoglobin is $C=(1-\Theta)C_t$, with $C_t$ the concentration outside the polymer. Crowding gives the
activity coefficient $\ln\gamma=8\varphi+15\varphi^2+24.48\varphi^3+35.30\varphi^4+47.4\varphi^5+65.9\varphi^6$ with
$\varphi=0.79\,C$ ($C$ in g/ml). The solubility of pure HbS is
$C_e^0=0.321-0.00883\,T+0.000125\,T^2+0.0924\,\Theta+0.098\,\Theta^3+0.235\,\Theta^{15}$ g/ml. The mixture with HbF and
other hemoglobin enters through the polymer probability $\Pi=X_S^2+0.8\,X_S X_A$ and the solubility of the mixture
(section~S1). The supersaturation is
\begin{equation}
x=\ln\!\left[\frac{\gamma(C_t)\,C}{\gamma(C_e)\,C_e}\right].
\end{equation}

A homogeneous nucleus forms after a delay. The delay ends when $\int_0^t ds/\tau_d(x(s))=1$ with
$\tau_d=113.6\exp(-3.446\,x)$~s. From then on nuclei form at the rate $JV$ in a cell of volume $V$ and are drawn from a
Poisson law with
\begin{equation}
J=J_0\exp\!\left[-\tfrac{1}{2}n^{*}x\right],\qquad n^{*}=18.2\,x^{-3},\qquad J_0=5.1\times10^{10}~\mathrm{cm^{-3}s^{-1}} .
\end{equation}
Here $n^{*}$ is the size of the critical nucleus and is continuous. Lu et al.\ round it up. The second case of this paper multiplies $J_0$ in this equation by 28.7. A fiber grows at each end with the speed
\begin{equation}
R=\beta\,a_e\left(e^{x}-1\right),\qquad \beta=\beta_0\exp(-E_a/R_g T),
\end{equation}
with $a_e=\gamma(C_e)C_e$ the activity of the solution at the solubility, $\beta_0=4.21\times10^{8}~\mathrm{mM^{-1}s^{-1}}$ (29,369~\si{\micro\meter} per g/dl and s at 2,222 molecules per \si{\micro\meter}) and
$E_a=9.14$~kcal/mol~\cite{aprelev2011}. Both ends grow. New fibers form on the surface of the fibers at the rate $J_s A_s$ per
length of fiber with the prefactor $J_{0s}=2.55\times10^{14}~\mathrm{cm^{-3}s^{-1}}$ (5,000 times the published $J_0$ in both cases), one
third of the nucleation barrier and $A_s=3041$~nm$^2$. So the number of new
fibers per length and time is $k_s=J_sA_s$.

The total length $\Lambda$ of fibers, the number $N_g$ of growing fibers and the number $N_f$ of fibers follow
\begin{equation}
\frac{d\Lambda}{dt}=2RN_g,\qquad \frac{dN_g}{dt}=k_s\Lambda-\frac{2R}{\ell_{\max}}N_g,\qquad \frac{dN_f}{dt}=k_s\Lambda ,
\end{equation}
with $\ell_{\max}=8~\si{\micro\meter}$, the size of a cell (section~S2 compares 4, 8 and 16~\si{\micro\meter}). Each homogeneous nucleus starts with one growing fiber. A
fiber of 1~\si{\micro\meter} holds 2,222 molecules, and the fiber length takes this much hemoglobin out of $C_t$. So $x$ falls as the polymer grows, and growth and nucleation stop at $x=0$ at the latest. The time step is 0.01~s. A
condition has 1,000 cells that differ only in their random nuclei. The oxygen pressure falls at once or with one time
constant. We read $R$ and $k_s$ at the first homogeneous nucleus and the number of domains $n$ (the number of homogeneous
nuclei) and the polymer $\Lambda$ at the end. The end is 60~s after a step and 60~s after six time constants of a slow loss. These four numbers enter the simulation.

Unless the text says otherwise a cell has 35.4~g/dl, HbS 85.4\%, HbF 11.3\%, 90~fl and 37\,$^\circ$C. These values lie inside the ranges of published patients~\cite{lu2019sickling}. The population of the cycle calculation has
84.6~fl and concentrations of $35.4\pm3.9$~g/dl (normal, cut to 22 to 48~g/dl). The spread is the hemoglobin distribution
width of patients in steady state~\cite{billett1988}. For comparison with published measurements (Fig.~\ref{fig:kinetics}
and figs.~S1 to S4) the composition, temperature and volume are those of the measurement.

\subsection*{Cell simulation}
The simulation uses the red-cell membrane of dissipative particle dynamics
(DPD)~\cite{hoogerbrugge1992simulating,espanol1995statistical,groot1997dissipative} in the engine
LAMMPS~\cite{plimpton1995}. Friction and random forces act in the membrane springs, and there are no solvent particles. We use DPD, one of the particle methods widely used for blood
cells~\cite{toscano2026graft,chai2024silico}, soft matter~\cite{chai2023dynamics} and collective motion~\cite{zhang2021deep,zhang2020deep}. The
membrane is a closed triangular mesh of 2,562 vertices with an average edge of 0.247~\si{\micro\meter}. Its area is 132.9~\si{\micro\meter\squared}
and its volume 92.5~\si{\micro\meter\cubed}. It follows the spring network of earlier work~\cite{fedosov2010multiscale,pivkin2008,li2005spectrin}. Spectrin networks also line the axon~\cite{chai2022periodic},
where coarse-grained networks describe their mechanics~\cite{chai2023dynamics}. Wormlike-chain springs with a hard stop at 2.2 times the rest length
set the shear modulus to 4.55~\si{\micro\newton\per\meter}. The bending energy of neighboring triangles sets the bending modulus to
$2.4\times10^{-19}$~J. A penalty keeps the total area and volume near their starting values. Measured values and the choice of the
resolution are in section~S4 (tables~S5 and~S6). The vertices have thermal motion with $k_BT=0.093$ units ($4.2\times10^{-21}$~J, 1.2\% below its value at 37\,$^\circ$C), and
the fibers have none. No fluid is
present inside or outside the cell. Length is in \si{\micro\meter}, one energy unit of the simulation is $4.55\times10^{-20}$~J, one force unit is
0.0455~pN, and the box is 24~\si{\micro\meter} wide and periodic.

A chain of beads 0.15~\si{\micro\meter} apart stands for a bundle of 100 fibers~\cite{lei2012predicting}. Stiff
springs and a bending angle hold the chain, with a bending rigidity of $1.1\times10^5$ units ($100^2$ times the $5.0\times10^{-25}$~N\,m$^2$ of one fiber~\cite{lu2016}; a measured value is twice this~\cite{wang2002}). Beads repel each other. The beads have drag and no thermal motion. A chain grows at its
ends (subsection~``Fibers stay inside the cell''). A new side chain starts beside a random bead of an older chain,
0.20~\si{\micro\meter} away and tilted from the direction of its parent by a random angle (half-normal, scale 12.5$^\circ$).
The seeds are 0.30~\si{\micro\meter} long. A seed that lies closer than 0.17~\si{\micro\meter} to another bead or than
0.20~\si{\micro\meter} to the membrane is refused, and after 20 tries the event is dropped. The tilt is a base value set by
hand. Edelstein and Crepeau reported fibers in stacked sheets that are rotated by about 26$^\circ$~\cite{edelstein1979}. This is
not a birth angle, and no paper gives the angle of a new fiber to its parent (sensitivity in section~S5 and table~S8).

\subsection*{Link rules}
The simulation takes four numbers from the model (table~S7 and section~S5). (1) The number of centers of domains equals the number
of homogeneous nuclei. Each center starts at cycle 0 as one chain of 0.30~\si{\micro\meter} in a random direction at a random
place. A bead of a chain is 6,000 times heavier than a vertex, so the membrane moves around the chain until it runs through the middle of the cell. To keep a cell in place the one
center of Fig.~2A, of Fig.~5, A to D, and of movie S1 starts in the middle of the cell on its longest axis (section~S8). Measurements support that a domain starts with a single nucleation event~\cite{ferrone1985,galkin2004}. (2) The growth speed $v$ of an end is $R$ at the first
nucleus. (3) The side-fiber rate $k$ is the rate at which the number of new fibers forms per length of fiber at the
first nucleus. (4) The pool is the final polymer. In the simulation
each end grows by $v f\exp(-F/F_0)\,\Delta t_c$ in a cycle of length $\Delta t_c$. Here $f=1-M/W$ is the free part of the pool $W$, $M$ the polymer that has
been made, $F$ the load on the end and $F_0=24.4$~pN. A cycle is 0.015~s in the runs of the map and gives a free end
0.075~\si{\micro\meter}. The membrane then has 10,000 steps of 0.001 time units to relax. The number of new side fibers in a
cycle is Poisson with mean $k M f\,\Delta t_c$. The same membrane, box, drag, contact, stall force, growth per cycle and steps per cycle are used in all runs of the map.

\subsection*{Fibers stay inside the cell}
\label{sec:hold}
A fiber that grows inside a cell presses on the membrane from within. In our simulation the membrane is a closed mesh
of 2,562 vertices joined by springs. Each spring follows a wormlike-chain law that ends at 2.2 times its rest
length~\cite{fedosov2010multiscale}. A bundle of fibers is a chain of beads 0.15~\si{\micro\meter} apart. Only the contact between the
beads and the membrane can keep a bead inside the cell. Our coupling has five parts for this (section~S3).

The first part is a contact with the triangles of the mesh and not with its vertices alone. A bead meets the
closest point of every triangle within 0.168~\si{\micro\meter}. The force is the repulsive part of the Lennard-Jones law
\begin{equation}
    F_c(d) = \frac{24\epsilon}{d}\left[2\left(\frac{d_0}{d}\right)^{12} - \left(\frac{d_0}{d}\right)^{6}\right],
  \qquad d < 2^{1/6} d_0 ,
  \label{eq:wca}
\end{equation}
where $d$ is the distance from the bead to that point, $d_0 = 0.15$~\si{\micro\meter} and
$\epsilon = 4.55\times10^{-20}$~J. The reaction goes to the three vertices of the triangle in proportion to the
barycentric weights of the closest point. So a bead meets the membrane as a closed surface. The force of one bead on
one triangle is capped at 228~pN. The same contact keeps the membrane from passing through itself.

The second part is growth inside the engine. The growth of an end is shared by its last two or three
bonds. Their rest lengths grow a little at every time step. At full speed an end gains 0.075~\si{\micro\meter} in a cycle of
10,000 steps. When the end section is long enough a new bead is put inside it and never beyond the tip. So the
tip moves forward smoothly and does not jump toward the membrane.

The third part lets growth feel the load. After every cycle we measure the load on each end. It is the
compression of the end bond over the cycle less its viscous part. In the next cycle the speed of the end is
multiplied by $\exp(-F/F_0)$ with $F_0 = 24.4$~pN. The rate at which a polymer end adds subunits falls exponentially with
the force against it~\cite{hill1981microfilament}. Lei and Karniadakis used this law for a polymer domain that
grows in a red cell~\cite{lei2012predicting}. An end whose load passes 114~pN stops for good. That is half the
cap of one bead on one triangle.

The fourth part makes the contact complete on many processors. Every processor holds the list of all triangles.
A pair is computed even when the bead and the triangle belong to two different processors.

The fifth part is a check of every bead after every cycle (winding number of the closed membrane).
A bead outside the cell stops the run as an error. A membrane spring at 2.0 times its rest length also stops it.

These parts leave a wide margin. To measure it we moved a bead along the normal through triangles of the resting cell (all 5,120 for the vertex contacts and
256 random ones for the face contact). The largest push back is the hold of that triangle. With the face contact the weakest
triangle holds 526~pN at rest and 231~pN on a mesh stretched twice. A repulsion between beads and vertices with
the same range holds nothing at 2\% of the resting triangles. There the gap between three vertices is wider than
its range. On a mesh stretched 1.2 times 68\% of the triangles hold nothing. A longer range of
0.40~\si{\micro\meter} closes these gaps at rest but holds only 1.6~pN on a mesh stretched twice. In 88 test runs with this coupling (17,076 cycles) and in the 168 runs of the shape map (9,640 and 16,238
cycles) no bead left the cell. The two largest end loads were 115~pN, and the limit of 114~pN stopped these ends. The closest bead
came within 0.131~\si{\micro\meter} of the membrane.

We then changed one part at a time (section~S3). One fiber of 6.6~\si{\micro\meter} grew at both ends along the long
axis of a resting cell for up to 100 cycles. Each coupling had three runs. With our coupling the fiber grew to
13.0~\si{\micro\meter} and stayed inside in every run. Its tips stayed about 0.15~\si{\micro\meter} from the membrane. With a
vertex contact of the same range a tip left the cell two cycles after it first came within the range of the
contact. The fiber was then 7.95~\si{\micro\meter} long and the end load below 0.23~pN. A vertex contact of range
0.40~\si{\micro\meter} held the fiber up to 11.0 to 11.2~\si{\micro\meter}. Then a tip passed the stretched membrane and the cell slid
back along the fiber. Just before, the end load was 23~pN and the longest membrane spring 1.8 times its rest length. On
a mesh stretched 1.75 times the weakest triangle of this contact holds 16~pN. Without the stall the face contact still held both
tips at end loads up to 131~pN. The fiber grew until a membrane spring reached twice its rest length.
Growth in jumps ended the same way. So the contact with the triangles keeps the fiber inside. The stall sets how far the fiber grows and
how hard it presses on the cell.

\subsection*{Runs and checks}
The runs of the shape map use a growth speed of 5~\si{\micro\meter} per s, cycles of 0.015~s, 1 to 40 centers, pools of 60,
120, 240 and 600~\si{\micro\meter} at a side-fiber rate of 2.3 per \si{\micro\meter} and s (84 runs), and pools of 240 and
600~\si{\micro\meter} at 0.575 and 0.144 (84 runs), with three seeds of the random numbers and a time limit of 3~s. A run ends when the
pool is used up and five more cycles have passed, at the time limit, when no growing end is left or when a membrane spring
reaches 2.0 times its rest length. A run is kept when no bead lies outside the membrane, no chain has crossed another, the
pool account is closed, the membrane temperature is within its limits and the chain bonds are near rest. The area and the volume must lie
within 3\% of the start. Of 84 runs at 2.3 all pass. At 0.575 and 0.144, 29 of 84 fail the 3\% rule and are left out of the
means and classes. No other rule fails. The case of Fig.~\ref{fig:speed} has one center, a growth speed of 0.15~\si{\micro\meter}
per s, a side-fiber rate of 0.0125 per \si{\micro\meter} and s and a pool of 60~\si{\micro\meter} (cycles of 0.5~s). Its fast
copy multiplies the speed and the rate by ten and cuts the cycle to 0.05~s. The runs with the first chain in the middle (section~S8) repeat these two cases, the three seeds of Fig.~2A and the run of movie S1. The runs of Fig.~\ref{fig:push} have one chain on the long axis of the cell, no
side fibers and a stall force of 950~pN, which the push never reaches (section~S4). All run on 8 processors.

\subsection*{Shape measures and classes}
The outline of a cell is the projection of its mesh along the thinnest direction of its gyration tensor, drawn at
0.08~\si{\micro\meter} per pixel, smoothed and cut at half height. The stretch is the ratio of the largest to the smallest caliper width
over that of the first frame. A point is a maximum of the distance from the outline to the center minus the ellipse with the same center and second
moments. The maximum must stand out by 0.3~\si{\micro\meter}. The longest point is the largest prominence, and
the circular factor is $4\pi A/p^2$ with the area $A$ and the perimeter $p$ of the outline. The roughness is the
root mean square distance of a vertex to a quadratic fit of its neighbors within 1~\si{\micro\meter}, over the value of the first frame.
A domain counts when its seed and its descendants have made at least 1~\si{\micro\meter} of chain. The alignment $S$ is the
nematic order of all chain segments. The class rules are fixed before the runs. Holly leaf: stretch 1.5 or more, at least two points on
opposite sides (one above 1~\si{\micro\meter}) and four points or more. Elongated: the same with at most
three points and straight. Classic sickle: the same with at most three points and bent. Granular: stretch below 1.2, no point above
1~\si{\micro\meter} and roughness of three times the first frame or more. Others are unclassified. The rules read the last
saved frame, and a case has a class when its three seeds agree (section~S7).

\subsection*{Repeated cycles}
In the cycle calculation each cell follows 4~min of 2\% oxygen and then a high-oxygen phase of 5 to 120~s of 20\% oxygen at
37\,$^\circ$C for 15 cycles. The oxygen pressure follows the gas with one time constant of 11~s. At the start the
solution has no polymer. A domain is one homogeneous nucleus and its descendants. Its fibers and their length grow
by the equations of the kinetic model while the solution is supersaturated. While it is undersaturated the
fibers lose length at their two ends at a total speed $2m\min[\beta a_e(1-e^x),r]$. Here $m$ is the melting factor and
$r=\beta\gamma(C_d)C_d$ is the off rate of the deoxygenated polymer in the same law, with the solubility $C_d$ of the
hemoglobin of the cell at zero oxygen. It is 1.77~\si{\micro\meter} per s at 35.4~g/dl. The fibers
go on melting after the switch to low oxygen until the solution is supersaturated again. The number of
fibers of a domain that survive is drawn at random. They stay one domain (together) or each of them is a domain (apart). A domain with no fiber left is gone. A new nucleation delay starts when the solution is
undersaturated, and the number of domains is counted in each cycle. The delay
of a cell is the time from the gas switch to 10\% of its largest polymer in that phase, counted after the polymer has reached
its minimum. A cell sickles in a phase when its polymer
reaches 1,000~\si{\micro\meter} of fiber (10~\si{\micro\meter} of chain). The scan of the melting factor runs for 5 cycles at 120~s of high oxygen. Control runs of 5
cycles have a melting factor of 100. Nearly all polymer melts in them, and a change of their delay comes from the oxygen alone (section~S9).
Section~S10 lists what is left out.

\subsection*{Experiment}
Discarded and anonymized blood samples of patients with sickle cell disease were obtained under protocols approved by
the Institutional Review Boards of Boston Children's Hospital and Massachusetts General Hospital. The red cells were
washed in PBS by centrifugation and suspended at 2\% hematocrit in PBS with 1\% bovine serum albumin. A 2\% solution
of dimethyl sulfoxide in PBS was added. The suspension was incubated for 1~h at room temperature and kept at
4\,$^\circ$C until the measurement. The cells were deoxygenated in the microfluidic device of Du et
al.~\cite{du2015}. A gas channel crosses above the channel of the cells, and a thin PDMS membrane separates the two.
The cells settled on the glass for 5~min. The gas was then switched to 2\% O$_2$ and 5\% CO$_2$ in N$_2$ at about
4.0~psi for 120~s. Bright-field videos were recorded at room temperature on an inverted microscope (Olympus IX71) with
a 60$\times$ oil objective (NA 1.25), at 5,472 $\times$ 3,648 pixels and 4 frames per s. A pixel is about
0.04~\si{\micro\meter}. The switch moves the membrane and shifts the image. We take the first large shift of the image
as time zero.

We looked through six videos of one sample, each of a different field. The cells of Figs.~\ref{fig:overview}A and~\ref{fig:exp} and fig.~S9
come from four of them and were picked by eye. Each cell was followed from frame to frame: a square of 13.5~\si{\micro\meter} around it
was found again in the next frame by normalized cross-correlation (OpenCV). For the frame 1~s before the switch the
cell was followed backward through the shift. The gray levels of each frame were shifted so that the background has the
same value in all frames. The contrast was not changed.

For Figs.~\ref{fig:overview}A and~\ref{fig:exp} the neighboring cells were faded. A frame of 35.6~\si{\micro\meter}
around the cell was smoothed with a Gaussian of 0.08~\si{\micro\meter}. A seeded watershed (SciPy) then grows the cell
from a small disc at its center, and the background from the edge of the frame, from all points farther than
10.3~\si{\micro\meter} from the center and from the dark inside of the other cells. In one frame (Fig.~\ref{fig:exp}C
at 120~s) the cell grows from its outline at 10.75~s. Up to 0.4~\si{\micro\meter} outside the outline the gray levels
are kept. Farther out their difference from the background is cut to 30\% over a ramp of 0.55~\si{\micro\meter}.
No pixel is moved, added or removed. Each frame is then centered on the outline. Fig.~S9 shows the frames without this
step.

\subsection*{Figures}
Data plots were drawn with Tecplot 360. Cells were rendered with OVITO~\cite{stukowski2010ovito} and its Tachyon and OSPRay renderers. The membrane is cut open or its near side is taken away where chains inside the cell are shown. The close-ups of a tip in Figs.~\ref{fig:overview} and~\ref{fig:push} show the near side as its mesh. A chain is drawn as a rope: one strand on the line of its beads and six strands wound around it with a pitch of 1.2~\si{\micro\meter}. The rope has an outer radius of 0.08 to 0.11~\si{\micro\meter}. The strands are a way of drawing and are not simulated.

\nocite{evans1976,waugh1979,henon1999,fedosov2010systematic,finch1973}
\bibliography{refs}

\section*{Acknowledgments}
Simulations were carried out at the Center for Computation and Visualization of Brown University.
\paragraph*{Funding:} Research reported in this publication was supported by the National Heart, Lung, and Blood Institute (NHLBI) and the National Institute of General Medical Sciences (NIGMS) of the National Institutes of Health under award numbers R01HL154150 (with supplement 3R01HL154150-06) and R01GM163243. Award R01HL154150, including the supplement, totals \textdollar{}1,269,793 to date and award R01GM163243 totals \textdollar{}394,808 to date, each with 100\% from federal sources. The content is solely the responsibility of the authors and does not necessarily represent the official views of the National Institutes of Health.
\paragraph*{Author contributions:} Conceptualization: Z.C., J.Z., G.E.K. Methodology: Z.C. Software: Z.C. Investigation: Z.C., J.Z. Formal analysis: Z.C. Resources: J.Z., M.D. Visualization: Z.C. Writing--original draft: Z.C. Writing--review and editing: Z.C., J.Z., H.L., M.D., G.E.K. Funding acquisition: G.E.K. Supervision: M.D., G.E.K.
\paragraph*{Competing interests:} The authors declare that they have no competing interests.
\paragraph*{Data, code, and materials availability:} All data needed to evaluate the conclusions of the paper are present in the
paper and the Supplementary Materials. All parameters of the model and the simulation are listed there.

\section*{Supplementary Materials}
\noindent This PDF file includes: Supplementary Text (sections S1 to S12), Figs. S1 to S9 and Tables S1 to S12.

\noindent Other Supplementary Material for this manuscript includes the following: Movies S1 to S3.

\end{document}